\documentclass[a4paper, 11pt, twoside, reqno, fleqn]{amsart}

\usepackage{mathrsfs}
\usepackage{upgreek}
\usepackage{bbm, bm}
\usepackage{amsmath, amssymb,latexsym, amsthm, mathtools}
\usepackage{tensor}
\usepackage{slantsc}
\usepackage{slashed}
\usepackage{tensor}

\usepackage[page]{appendix}

\usepackage[T1]{fontenc}
\usepackage{microtype}
\usepackage{enumerate}

\usepackage{soul}
\usepackage{mathtools}

\usepackage{marginnote}

\usepackage{color}
\usepackage{graphicx}
\usepackage[dvipsnames]{xcolor}
\usepackage{epstopdf}
\usepackage{caption, subcaption}
\usepackage{tikz}
\usetikzlibrary{arrows.meta,shapes.geometric}

\usepackage{titlesec}

\titleformat{\section}{\normalfont\Large\bfseries}{\thesection.}{0.5em}{}
\titleformat{\subsection}{\normalfont\large\bfseries}{\thesubsection}{0.5em}{}
\titleformat{\subsubsection}{\normalfont\normalsize\bfseries}{\thesubsubsection}{0.5em}{}

\newcommand{\para}[1]{\par\addvspace{\medskipamount}\noindent{\bf #1.}}

\usepackage[onehalfspacing]{setspace}

\usepackage{hyperref}
\hypersetup{
    colorlinks,
    citecolor=cyan,
    linkcolor=Orchid,
    filecolor=magenta,
    urlcolor=cyan,
    breaklinks=true,
	pdfencoding=auto,
  	psdextra,
    pdftitle={On the late-time behavior of the non-tilted massless Einstein–Vlasov system in Bianchi type VI₀ cosmologies},
    pdfauthor={Hamed Barzegar, Quentin Vigneron}
}

\usepackage{enumitem}
\usepackage{comment}
\usepackage{import}

\usepackage[capitalise]{cleveref}

\usepackage[a4paper,margin=1in]{geometry}
\usepackage{layout}

\numberwithin{equation}{section}
\makeatletter
\def\cref@addtoreset#1#2{\expandafter\@cons\csname cl@#2\endcsname{{#1}}}
\makeatother

\newcommand{\R}{\mathbb R}

\newcommand{\CN}{\mathcal{N}}

\newcommand{\cas}{\bm{\mathscr{C}}}

\DeclareMathOperator{\diag}{diag}

\newtheorem{theorem}{Theorem}[section]
\newtheorem{lemma}[theorem]{Lemma}
\newtheorem{definition}[theorem]{Definition}
\newtheorem{proposition}[theorem]{Proposition}
\newtheorem{corollary}[theorem]{Corollary}
\newtheorem{mainthm}{Theorem}

\crefname{mainthm}{Theorem}{Theorems}
\Crefname{mainthm}{Theorem}{Theorems}
\newtheoremstyle{mystyle}
  {}
  {}
  {\normalfont}
  {}
  {\bfseries}
  {.}
  { }
 {\thmname{#1}\thmnumber{ \bfseries#2}\thmnote{ (#3)}}
\theoremstyle{mystyle}
\newtheorem{remark}[theorem]{Remark}

\newcommand{\p}{\partial}

\newcommand{\geff}{\upgamma_{\rm eff}}

\newcommand{\diff}{\mathrm{d}}
\newcommand{\bdiff}{\mathbf{d}}

\DeclareMathOperator\supp{supp}

\newcommand{\tsigp}{\widehat{\Sigma}_+}
\newcommand{\tsign}{\widehat{\Sigma}_-}
\newcommand{\nhat}{\widehat{N}}

\newcommand{\absol}[1]{|#1|}
\newcommand{\absolg}[1]{|#1|_{\bm g}}

\newcommand{\pmeasure}{\bm{\varpi}_x}

\newcommand{\En}{\mathscr{E}}

\newcommand{\ntp}{\widehat{N}_+}
\newcommand{\GC}{\mathrm{GC}}
\newcommand{\wm}{w_-}
\newcommand{\mfd}{\mathcal{M}}
\newcommand{\sfg}{\bm{\mathsf{g}}}
\newcommand{\sfp}{\bm{\mathsf{p}}}

\newcommand{\e}{\mathbf{e}}
\newcommand{\w}{\mathbf{w}}

\newcommand{\dprime}[1]{{#1}'}

\AddToHook{env/equation/before}{\ifhmode\unskip\fi}
\AddToHook{env/equation*/before}{\ifhmode\unskip\fi}

\usepackage[backend=biber,     sorting=none,
 isbn=false,  date=year, url=false, doi=true, giveninits, sortcites, maxnames=3]{biblatex}

\renewbibmacro{in:}{}
\DeclareFieldFormat[article]{volume}{\textbf{#1}}

\newbibmacro{string+doi}[1]{\iffieldundef{doi}{#1}{\href{https://doi.org/\thefield{doi}}{#1}}}
\DeclareFieldFormat{title}{\usebibmacro{string+doi}{\mkbibemph{#1}}}
\DeclareFieldFormat[article]{title}{\usebibmacro{string+doi}{\mkbibquote{#1}}}
\DeclareFieldFormat[unpublished]{title}{\usebibmacro{string+doi}{\mkbibquote{#1}}}
\DeclareFieldFormat[incollection]{title}{\usebibmacro{string+doi}{\mkbibquote{#1}}}

\usepackage{orcidlink}
\usepackage[foot]{amsaddr}

\makeatletter
\def\@tocline#1#2#3#4#5#6#7{\relax
  \ifnum #1>\c@tocdepth
  \else
    \par \addpenalty\@secpenalty\addvspace{#2}%
    \begingroup \hyphenpenalty\@M
    \@ifempty{#4}{%
      \@tempdima\csname r@tocindent\number#1\endcsname\relax
    }{%
      \@tempdima#4\relax
    }%
    \parindent\z@ \leftskip#3\relax \advance\leftskip\@tempdima\relax
    \rightskip\@pnumwidth plus4em \parfillskip-\@pnumwidth
    #5\leavevmode\hskip-\@tempdima
      \ifcase #1
       \or\or \hskip 1em \or \hskip 2em \else \hskip 3em \fi%
      #6\nobreak\relax
    \hfill\hbox to\@pnumwidth{\@tocpagenum{#7}}\par
    \nobreak
    \endgroup
  \fi}
\makeatother

\begin{document}

\title[Non-tilted massless Einstein--Vlasov system in Bianchi VI$_0$]{On the late-time behavior of the non-tilted massless Einstein--Vlasov system in Bianchi type VI$_0$ cosmologies}

\author{Hamed Barzegar\orcidlink{0000-0002-6472-3115}$^{1, 3}$\textsuperscript{*}}
\email{hamed.barzegar@univie.ac.at}
\thanks{\textsuperscript{*}Corresponding author.}
\author{Quentin Vigneron\orcidlink{0000-0002-7494-0455}$^{2, 3}$}
\email{quentin.vigneron@ens-lyon.fr}

\address{$^{1}$University of Vienna, Faculty of Physics, Boltzmanngasse 5, 1090 Vienna, Austria}

\address{$^{2}$Institute of Astronomy – Faculty of Physics, Astronomy and Informatics – Nicolaus Copernicus University, Grudzi\k{a}dzka 5, 87-100 Toru\'n, Poland}
\address{$^{3}$ENS de Lyon, Université Lyon 1,  CNRS, CRAL, UMR 5574, Lyon, France}

\date{\today}

\begin{abstract}
    We study the late-time behavior of spatially homogeneous cosmological models of Bianchi type VI$_0$ that contain massless collisionless particles with a reflection-symmetric distribution, i.e., non-tilted solutions of the massless Einstein--Vlasov system. For a radiation fluid, such models approach the Collins solution. We show that this is not the case for collisionless radiation with a smooth distribution of particles. Instead, we find a one-parameter family of self-similar solutions, which we call the generalized Collins solutions, in which the particles move along the two slowly expanding directions, in both orientations. We prove that this family is future stable: every solution that starts close to it converges to one of its members, the geometry at a rate that we show to be sharp and the matter at a faster rate. The proof combines an energy method with a quantity that is conserved along the motion of every particle and divides the particles into classes that never mix. The particles that are not aligned with the slowly expanding directions either turn toward them, or lose their energy faster than the others.
\end{abstract}

\maketitle

\section{Introduction}\label{Sec: intro}

Mathematical cosmology studies the long-time behavior of solutions of the Einstein equations that model the Universe. Beyond the isotropic FLRW models, the simplest such models are the spatially homogeneous spacetimes, i.e., the Bianchi models and the Kantowski--Sachs spacetimes. Their dynamics has been studied for vacuum (e.g.,~\cite{Ringstrom-Cauchy, RingstromBookTopology}), perfect fluids (see~\cite{EllisWainwright, Coley-Book}), scalar fields (e.g.,~\cite{Coley-Book, FajmanHeisselMaliborski}) and other matter models (e.g.,~\cite{RendallBook, NormannHervik2020}). In this paper, the matter consists of collisionless particles, which interact only through gravity and are described by the Einstein--Vlasov system. This model is used for galaxies or clusters of galaxies (cf.~\cite{Andreasson2002, RendallIntro1996, RendallBook}). In contrast to a perfect fluid, its pressure can be different in different directions, and this can change the late-time behavior of the Universe.

\para{Known results} Spatially homogeneous solutions of the Einstein--Vlasov system were first studied mathematically by Rendall~\cite{Rendall93Cencorship, Rendall95GlobalProperties, Rendall96}. Results on the late-time behavior trade symmetry against the size of the data. Under additional assumptions, such as a diagonal metric in Bianchi type I or an additional rotational symmetry (which suffices in Bianchi class A, type III and Kantowski--Sachs~\cite{RendallTod99}), the Vlasov equation can be solved explicitly, the Einstein--Vlasov system reduces to ordinary differential equations, and dynamical systems methods give results for large data~\cite{RendallTod99, RendallUggla2000, HeinzleUggla06, CalogeroHeinzle2009, CalogeroHeinzle2010, CalogeroHeinzle2011, Heissel2012, FajmanHeissel2019}, although even then the global dynamics is not always completely resolved~\cite{RendallTod99, RendallUggla2000}. With fewer symmetry assumptions, the future stability of the late-time states has been proved for small perturbations, for massive particles in Bianchi types I~\cite{NungesserI2010}, II and VI$_0$~\cite{NungesserIIV0, NungesserDiagonal2013}, and V~\cite{NungesserBianchiV}, and for massless particles in Bianchi types I~\cite{BarzegarFajmanHeissel2020}, II and V~\cite{Barzegar2020IIV}. In Bianchi type VII$_0$, the shear of massless solutions remains small but need not tend to zero~\cite{LeeNungesserStalker2022}. Related results concern the breaking of self-similarity for massive particles~\cite{LeeNungesser2018}, Bianchi type I with massive particles and a magnetic field~\cite{LeeNungesser2023}, and spatially homogeneous models with a positive cosmological constant~\cite{Lee2004, LubbeMena2023}. Already in Bianchi type II, collisionless radiation behaves differently from a radiation fluid: its late-time state is not the Collins--Stewart solution of the radiation fluid~\cite{EllisWainwright}, but the generalized Collins--Stewart solution of Calogero and Heinzle~\cite{CalogeroHeinzle2011}, whose pressure is maximally anisotropic~\cite{Barzegar2020IIV}. For massless particles in Bianchi type VI$_0$, which admits no rotational symmetry~\cite{RendallTod99}, the late-time behavior has remained open. The method of~\cite{Barzegar2020IIV} does not apply in this case (cf.~\cite[Remark~4.7]{Barzegar2020IIV} and \Cref{rem_II_vs_VI0}): the matter terms in the equations for the geometry do not become small, so that the motion of the particles has to be controlled in detail. This paper addresses this case.

\para{The Collins solution} For a non-tilted radiation fluid, i.e., a fluid at rest with respect to the homogeneous slices, Bianchi type VI$_0$ models approach the Collins solution~\cite{Collins71}, \cite[Section~6.2.1]{EllisWainwright}. A natural guess is that the same holds for collisionless radiation. We show that this is not the case: a solution of the massless Einstein--Vlasov system can approach the Collins solution only if all particles move in the two planes $p_2 = \pm p_3$ of momentum space (\Cref{prop: Collins}). This is impossible if the particles are described by a distribution function, rather than by a measure concentrated on these planes.

\para{The generalized Collins solutions} Instead, we find that the relevant late-time states of collisionless radiation form a one-parameter family of self-similar solutions, which we call the generalized Collins solutions $\GC(\wm)$, $\wm \in [-1,1]$ (\Cref{prop: GC}). In these solutions, the particles move along the two slowly expanding directions $\pm\e_2$ and $\pm\e_3$, in both orientations, and $\wm$ measures how the energy is split between them. The $\GC$ solutions expand in the same way as the late-time state of tilted radiation fluids, at which the fluid moves at the speed of light along one of these directions~\cite{Hervik2004VI0}. For collisionless particles, the motion along these directions comes in counter-propagating pairs, so that the matter is not tilted (\Cref{sec_perfect_fluid_attractor}).

\para{Main results} Our main result, \Cref{thm_A}, states that the $\GC$ family is future stable: if the geometry is initially close to a $\GC$ solution and most of the energy is carried by particles that move close to the directions $\pm\e_2$ and $\pm\e_3$, then the solution converges to a member $\GC(\wm^\infty)$  of the family. The geometry converges at the rate $t^{-1/3}$, which is sharp, and the matter at the rate $t^{-2/3}$. If, in addition, initially no particle has its momentum in the planes $p_2 = \pm p_3$, then the normalized momentum of every particle converges to one of the directions $\pm\e_2$, $\pm\e_3$ (\Cref{thm_B}).

\para{Mechanism} The key to the proof is a quantity that is conserved along the motion of every particle, namely the Casimir function $\cas = p_2^2 - p_3^2$ of the Lie algebra of Bianchi type VI$_0$ (\Cref{lem_casimir}). It divides the particles into classes that never mix (\Cref{fig_sphere}). Close to the $\GC$ family, the particles with $\cas > 0$ turn toward $\pm\e_2$, and those with $\cas < 0$ toward $\pm\e_3$. The particles with $\cas = 0$ never reach these directions. However, their momenta keep a large component along $\e_1$, the direction of fastest expansion. Hence, they lose their energy faster than the other particles, and their share of the energy tends to zero. The particles close to the set $\{\cas = 0\}$, i.e., to these planes, behave in the same way for a long time, before they turn toward $\pm\e_2$ or $\pm\e_3$. Both effects, the alignment of most particles and the faster redshift of the others, make the matter decay faster than the perturbation of the geometry, so that the matter does not slow down the convergence of the geometry. Note that the momenta approach the axes $\pm\e_2$, $\pm\e_3$ at the same rate $t^{-1/3}$ as the geometry. However, the matter enters the equations for the geometry only through averages of quantities that are quadratic in the deviation of the momenta from these axes, such as the energy fraction along $\e_1$. These averages decay as $t^{-2/3}$. Moreover, the share of the energy of the particles close to $\{\cas = 0\}$ decays at least as $t^{-2/5}$. If the initial data are far from the $\GC$ family, e.g., if most particles initially move close to the planes $p_2 = \pm p_3$, then the late-time behavior remains open. Nevertheless, such a solution cannot converge to the Collins solution, and if it converges to a fixed point at all, this fixed point is a $\GC$ solution (\Cref{sec_discussion_Collins_radiation}).

\para{Method} We follow the strategy of~\cite{BarzegarFajmanHeissel2020, Barzegar2020IIV}: we linearize the equations, at each time $t$, at the $\GC$ solution $\GC(\wm(t))$, which varies slowly, and we close a bootstrap argument with an energy method. The new ingredient is the control of the matter along the motion of the individual particles, based on the conservation of $\cas$.

\para{Outline} \Cref{Sec: Preliminaries} collects the preliminaries, and \Cref{sec_system_VI0} derives the equations of the massless Einstein--Vlasov system with Bianchi type VI$_0$ symmetry and the motion of the particles. \Cref{Sec: results} contains the fixed points, the main theorems, and the comparison with the Collins solution and with tilted perfect fluids. \Cref{sec_main_result_proof} contains the proofs.

\section{Preliminaries}\label{Sec: Preliminaries}

\subsection{Notation}\label{Sec: notation}

We consider a Lorentzian manifold $\mfd = M \times \mathcal{I}$, where $\mathcal{I} \subset \R$ is an open interval and $M$ is a three-dimensional Lie group (cf.~Section~\ref{Sec: Bianchi} below). Tensors written without indices, such as vector fields, $1$-forms, metrics and volume forms, are set in boldface. The Lorentzian metric on $\mfd$ and the induced Riemannian metric on $M_t$ are denoted by $\sfg$ and $\bm g$, respectively (cf.~\eqref{eq: metric}), with components $\mathsf{g}_{\alpha\beta}$ and $g_{ij}$.
The Levi-Civita connections of the spacetime and spatial hypersurfaces are denoted by $\nabla$ and $D$, respectively. Greek indices run from $0$ to $3$ and Latin indices from $1$ to $3$. Repeated indices are summed unless stated otherwise. Components are always taken with respect to the frame $\{\e_\mu\}$ of Section~\ref{Sec: Bianchi}. By abuse of notation, we write $\det g$ and $\det \mathsf{g} = - \det g$ for the determinants of the component matrices in the given frame. We write $\left|\cdot\right|_{\bm h}$ for the norm of a vector or a symmetric tensor with respect to a given metric $\bm h$, whereas $|\cdot|$ denotes the Euclidean norm of a vector in $\R^n$ and the induced operator norm of a matrix. Finally, $C$ denotes a positive constant that does not depend on the solution, and its value may change from line to line.

\subsection{Bianchi models}\label{Sec: Bianchi}

We briefly introduce the Bianchi models and refer the reader to, e.g., \cite{EllisWainwright, Barzegar2020IIV, 2025_Vigneron_ThurstonBianchi, Ringstrom-Cauchy} for more detailed discussions. A Bianchi spacetime is a spatially homogeneous spacetime whose isometry group contains a three-dimensional Lie group $M$ acting simply transitively on spacelike hypersurfaces, the \emph{surfaces of homogeneity}. These foliate the spacetime, so that $\mfd = M \times \mathcal{I}$ with leaves $M_t \coloneqq M \times \{t\}$. Let $t$ be the proper time along the geodesics orthogonal to the leaves, $\e_0 \coloneqq \bm{\p}_t$, and let $\{\e_i\}$ be a left-invariant frame on $M$, transported to every leaf by $[\e_0, \e_i] = \bm 0$, with dual frame $\{\w^i\}$. Then, $ [\e_i, \e_j] = \tensor{C}{_{ij}^k}\, \e_k$, with the \emph{structure constants} $\tensor{C}{_{ij}^k}$ of the Lie algebra of $M$, and the metric reads
\begin{equation}\label{eq: metric}
    \sfg
    =
    - \bdiff t \otimes \bdiff t
    +
    \bm g
    \,; \qquad
    \bm g
    \coloneqq
    g_{i j} (t)\, \w^i \otimes \w^j
    \,.
\end{equation}
Hence, the Einstein equations reduce to ordinary differential equations for $g_{ij}(t)$. The structure constants decompose uniquely as
\begin{equation*}
    \tensor{C}{_{ij}^k}
    =
    \epsilon_{i j \ell} n^{k \ell}
    +
    a_i \tensor{\delta}{^k_j}
    -
    a_j \tensor{\delta}{^k_i}
    \,,
\end{equation*}
where $n^{ij}$ is a constant symmetric matrix and $a_i$ is a constant vector. Bianchi class A is characterized by $a_i = 0$, equivalently $\tensor{C}{_{ij}^j} = 0$. In class A, a change of frame can diagonalize $n^{ij}$, and the Bianchi type is determined by the signs of the diagonal components $\hat{n}_i$ in that frame.

\emph{Bianchi type VI$_0$} corresponds to
\begin{equation*}
    \hat{n}_1
    =
    0
    \,, \qquad
    \hat{n}_2
    =
    1
    \,, \qquad
    \hat{n}_3
    =
    -1
    \,,
\end{equation*}
and the only non-vanishing structure constants are
\begin{equation}\label{eq_structure_constants_VI0}
    \tensor{C}{_{3 1}^2}
    =
    1
    =
    - \tensor{C}{_{1 3}^2}
    \,, \qquad
    \tensor{C}{_{2 1}^3}
    =
    1
    =
    - \tensor{C}{_{1 2}^3}
    \,.
\end{equation}
The map $\e_1 \mapsto \e_1$, $\e_2 \leftrightarrow \e_3$ preserves \eqref{eq_structure_constants_VI0}; it is an automorphism of the Lie algebra.

\begin{remark}
A cosmological spacetime is often assumed to admit a compact Cauchy hypersurface. The group $M$ of type VI$_0$ is not compact, but it admits compact quotients by discrete subgroups (cf.~\cite{Rendall95GlobalProperties, 2025_Vigneron_ThurstonBianchi}). We therefore consider \emph{locally spatially homogeneous} spacetimes, i.e., spacetimes in which every point has a neighborhood isometric to an open subset of a spatially homogeneous spacetime. Since all quantities below are spatially constant, compactness plays no role in our analysis. The only exception occurs if the discrete subgroup $\Gamma$ is contained in the isometry group of the Thurston geometry $\mathit{Sol}$, but not in the Bianchi type VI$_0$ group itself. In this case, $M/\Gamma$ admits a locally spatially homogeneous metric of type VI$_0$ only if $g_{22} = g_{33}$, i.e., $N_2 = -N_3$ \cite{1998_Kodama, 2002_Kodama}. As this must hold at all times, \eqref{eq_dt_N_p} and~\eqref{eq_dt_Sigma_m} then give $N_+ = \Sigma_- = \wm = 0$, so that only $\GC(0)$ occurs in \Cref{thm_A}.
\end{remark}

\subsection{\texorpdfstring{($3+1$)}{(3+1)}-equations}

In the frame $\{\e_0, \e_i\}$, we define (cf., e.g., \cite{RendallBook, 2012_Gourgoulhon_formalism})
\begin{equation}\label{eq: matter variables}
    \rho
    \coloneqq
    T_{00}
    \,, \qquad
    j_i
    \coloneqq
    - T_{0i}
    \,, \qquad
    S_{ij}
    \coloneqq
    T_{i j}
    \,, \qquad
    S
    \coloneqq
    g^{ij} S_{ij}
    \,,
\end{equation}
the energy density, the matter current density and the spatial part of the energy-momentum tensor $T_{\alpha\beta}$. The Einstein equations $G_{\alpha \beta} = 8 \pi T_{\alpha \beta}$ in their $(3+1)$-form decompose into the constraint and evolution equations, which for the metric \eqref{eq: metric} read (cf., e.g., \cite{RendallBook})
\begin{subequations}\label{eq_31_system}
\begin{align}
    \p_t g_{i j}
    &\eqqcolon
    - 2 k_{i j}
    \,, \label{eq: gevolution} \\
    R
    -
    k^{ij} k_{ij}
    +
    k^2
    &=
    16 \pi \rho
    \,,\label{eq_Hamilton_31} \\
    D^j k_{i j}
    &=
    8 \pi j_i
    \,,\label{eq_mconstraints} \\
    \p_t k_{i j}
    &=
    R_{i j}
    +
    k \, k_{i j}
    -
    2 k_{i \ell} \, \tensor{k}{^\ell_j}
    -
    8 \pi \left( S_{i j} - \frac{1}{2} S g_{ij} \right)
    -
    4 \pi \rho g_{ij}
    \,.\label{eq_dt_kij_31}
\end{align}
\end{subequations}
Here, $R_{ij}$ are the components of the spatial Ricci tensor of $\bm g$, $R \coloneqq g^{ij} R_{ij}$, and $k_{ij}$ and $k \coloneqq g^{ij} k_{ij}$ are the second fundamental form of $M_t$ and its trace. We decompose
\begin{equation}\label{eq: decomposition of kij}
    k_{ij}
    =
    \sigma_{ij}
    -
    H g_{i j}
\end{equation}
into the trace-free \emph{shear tensor} $\sigma_{ij}$ and the Hubble parameter $H \coloneqq - k/3$.

We use the Hubble-normalized variables of \cite{EllisWainwright} (see also \cite{Barzegar2020IIV, BarzegarFajmanHeissel2020}), i.e., the normalized shear and density parameter
\begin{equation}\label{eq_def_Omega}
    \tensor{\Sigma}{^i_j}
    \coloneqq
    H^{-1} \tensor{\sigma}{^i_j}
    \,, \qquad
    \Omega
    \coloneqq
    \frac{8 \pi \rho}{3 H^2}
    \,.
\end{equation}
Moreover, we use the deceleration parameter $q \coloneqq -1- \p_t H/H^2$, equivalently,
\begin{equation}\label{eq:timederofHinv}
    \p_t (H^{-1})
    =
    1
    +
    q
\,.
\end{equation}
\begin{remark}\label[remark]{rem: time origin}
The model considered here is future geodesically complete \cite{Rendall95GlobalProperties}, and has $k<0$, i.e., $H>0$, for all times \cite{Rendall93Cencorship}. 
Using \eqref{eq:timederofHinv}, we can therefore choose the time origin as
$t_0 = [(1+\hat q) H(t_0)]^{-1}$, where $\hat q$ is the value of $q$ at the fixed point of interest.
(For the case at hand, $t_0 = 5/[9 H(t_0)]$, where $9/5$ is the value of $1+q$ at the $\GC$ solutions (cf.~\eqref{eq_fixed_point_GC}).)
\end{remark}

\subsection{Massless Vlasov matter}\label{sec_Vlasov}

We give a short introduction to Vlasov matter in general relativity and refer to \cite{Andreasson2002, RendallIntro1996, RendallBook, SarbachZannias2014} for details. In this work, we assume that all particles are massless and move along future-directed null geodesics. They are described by a distribution function $f_{\mathcal{P}}: \mathcal{P} \rightarrow [0, \infty)$ on the mass shell
\begin{equation*}
    \mathcal{P}
        \coloneqq
            \{
                (x,\sfp) \in T\mfd : \sfg(\sfp, \sfp) = 0,  \,  p^0 > 0
            \}
    \,,
\end{equation*}
where $\sfp = p^\mu \e_\mu$, i.e., $p^\mu$ are the components of $\sfp$ in the frame $\{\e_\mu\}$ of Section~\ref{Sec: Bianchi}. We write $\sfp = p^0 \e_0 + \bm p$ with the spatial momentum $\bm p \coloneqq p^i \e_i \in T_x M_t$. Moreover, on $\mathcal{P}$, we have $p^0 = \absolg{\bm p}$, i.e., the energy of a particle measured by the observers with four-velocity $\e_0$ is $\absolg{\bm p}$.

In the absence of collisions, $f_{\mathcal{P}}$ is transported along the geodesic flow: it is constant along the curves $\lambda \mapsto (\gamma(\lambda), \dot{\bm\gamma}(\lambda))$, where $\gamma$ is a null geodesic. In the $\{\e_\mu\}$-frame, the geodesic equation $\nabla_{\dot{\bm\gamma}}\dot{\bm\gamma} = \bm 0$ for $\sfp = \dot{\bm\gamma}$ reads $\diff p^\mu/\diff\lambda = - \tensor{\Gamma}{^\mu_{\alpha\beta}}\, p^\alpha p^\beta$ with the connection coefficients $\tensor{\Gamma}{^\mu_{\beta\alpha}} \coloneqq \w^\mu(\nabla_{\e_\alpha} \e_\beta)$, where $\w^0 \coloneqq \bdiff t$. Hence, $f_{\mathcal{P}}$ satisfies the \emph{transport equation}
\begin{equation}\label{eq: transport}
    \mathbf L_{\sfg} f_{\mathcal{P}}
    =
    0
    \,; \qquad
    \mathbf L_{\sfg}
    \coloneqq
    p^\mu \e_\mu
    -
    \tensor{\Gamma}{^\mu_{\alpha\beta}}\, p^\alpha p^\beta \, \bm \p_{p^\mu}
    \,,
\end{equation}
where the geodesic spray $\mathbf L_{\sfg}$ is tangent to $\mathcal{P}$. On $\mathcal{P}$, $p^0 = \absolg{\bm p}$ is determined by $(x, \bm p)$. As in \cite{BarzegarFajmanHeissel2020, Barzegar2020IIV}, we therefore work with $f \coloneqq f_{\mathcal{P}} \circ \mathrm{pr}^{-1}$, where $\mathrm{pr}: (x, p^0, \bm p) \mapsto (x, \bm p)$. Dividing \eqref{eq: transport} by $p^0$ gives the \emph{Vlasov equation}
\begin{equation}\label{eq: Vlasov}
    \p_t f
    +
    \frac{p^i}{p^0}\, \e_i(f)
    -
    \frac{1}{p^0}\, \tensor{\Gamma}{^i_{\alpha\beta}}\, p^\alpha p^\beta \, \frac{\p f}{\p p^i}
    =
    0
    \,.
\end{equation}

The distribution function determines the energy-momentum tensor
\begin{equation*}
    T^{\alpha \beta} [f_{\mathcal{P}}]
    \coloneqq
    \int_{\mathcal{P}_x} f_{\mathcal{P}}(x,\sfp)\, p^\alpha p^\beta \, \bm{\varpi}_{\mathcal{P}_x}
    \,; \qquad
    \bm{\varpi}_{\mathcal{P}_x}
    \coloneqq
    \frac{\sqrt{|\det \mathsf{g}|}}{- p_0}\, \bdiff p^1 \wedge \bdiff p^2 \wedge \bdiff p^3
    =
    \frac{1}{p^0}\, \pmeasure
    \,,
\end{equation*}
where $-p_0 = p^0 = \absolg{\bm p}$ and
\begin{equation*}
    \pmeasure
    \coloneqq
    \sqrt{\det g}\, \bdiff p^1 \wedge \bdiff p^2 \wedge \bdiff p^3
    \,.
\end{equation*}
Following \cite{SarbachZannias2014}, $\bm{\varpi}_{\mathcal{P}_x}$ is the volume form of the metric induced by $\sfg$ on the fiber $\mathcal{P}_x \coloneqq \mathcal{P} \cap T_x\mfd$, and $\pmeasure$ is the volume form of $\bm g$ on $T_x M_t \cong \R^3$. The fibers are oriented by the coordinates $(p^1, p^2, p^3)$, and all momentum integrals below are integrals of these volume forms over the oriented fibers. Then, \eqref{eq: matter variables} reads
\begin{equation}\label{eq_T_components}
    \rho
    =
    \int_{\R^3\setminus\{0\}} f \absolg{\bm p} \, \pmeasure
    \,, \qquad
    j_i
    =
    \int_{\R^3\setminus\{0\}} f \, p_i \,  \pmeasure
    \,, \qquad
    S_{ij}
    =
    \int_{\R^3\setminus\{0\}} f \, \frac{p_i p_j }{\absolg{\bm p}} \, \pmeasure
    \,,
\end{equation}
where $p_i = g_{ij} \, p^j$. As $g^{ij} p_i p_j = \absolg{\bm p}^2$, massless particles have $S = \rho$.

Compatibility with the Bianchi symmetry means that $f = f(t, \bm p)$ does not depend on $x$, so the second term in \eqref{eq: Vlasov} vanishes. The last term is simplest in the covariant components $p_i = \sfg(\sfp, \e_i)$, which we use as momentum variables from now on (cf.~\cite{RendallBook, NungesserDiagonal2013}). In these variables, \eqref{eq: Vlasov} becomes (Appendix~\ref{App: Vlasov})
\begin{equation}\label{eq_Vlasov_Bianchi}
    \p_t f
    +
    \frac{1}{\absolg{\bm p}}\, \tensor{C}{_{ji}^\ell}\, p^j p_\ell \, \frac{\p f}{\p p_i}
    =
    0
    \,.
\end{equation}

\para{The characteristics} From~\eqref{eq_Vlasov_Bianchi}, $f$ is constant along the \emph{characteristics}, i.e., the curves $\bm P(t)$ with $\bm P(t_0) = \bar{\bm p}$ defined as
\begin{equation}\label{eq_characteristics}
    \frac{\diff P_i}{\diff t}
    =
    \frac{1}{\absolg{\bm P}} \, \tensor{C}{_{ji}^\ell} \, P^j P_\ell
    \,, \qquad
    P^j
    =
    g^{jk} P_k
    \,.
\end{equation}
Here, $\bm P \coloneqq P^j \e_j$ is the spatial momentum along the characteristic, so that $\absolg{\bm P} = (g^{ij} P_i P_j)^{1/2}$.
We assume that $f(t_0, \cdot)$ has compact support in $\R^3 \setminus \{0\}$; by \eqref{eq_characteristics} this holds for all $t$. 

The flow $\bar{\bm p} \mapsto \bm P(t, \bar{\bm p})$ of the characteristics with $\bm P(t_0, \bar{\bm p}) = \bar{\bm p}$ preserves the volume form $\bdiff p_1 \wedge \bdiff p_2 \wedge \bdiff p_3$ (Appendix~\ref{App: Vlasov}), in terms of which $\pmeasure = (\det g)^{-1/2}\, \bdiff p_1 \wedge \bdiff p_2 \wedge \bdiff p_3$. Together with $f(t, \bm P(t)) = f(t_0, \bm P(t_0))$, this means that integrals of $f$ against functions of $\bm p$ can be computed as integrals against $f(t_0,\cdot)$, with the functions evaluated along the characteristics.

For a function $\varphi(t, \bm p)$, we denote by $\varphi'$ its derivative along the characteristics with respect to $\tau \coloneqq \int H\, \diff t$, i.e.,
\begin{equation}\label{eq_def_prime}
    \varphi'\big(t, \bm P(t)\big)
    \coloneqq
    \frac{1}{H}\, \frac{\diff}{\diff t}\, \varphi\big(t, \bm P(t)\big)
    \,.
\end{equation}
In particular, $f' = 0$, and $\varphi' = \diff\varphi/\diff\tau$ if $\varphi$ depends only on $t$, e.g., for $\rho$ or $H$.

\para{Reflection symmetry} As in \cite{Rendall96, NungesserDiagonal2013, Barzegar2020IIV}, we restrict ourselves to \emph{non-tilted} solutions, i.e., $j_i = 0$. For such solutions, the frame can be chosen with structure constants~\eqref{eq_structure_constants_VI0} and such that the metric and extrinsic curvature are diagonal for all times (cf.~\cite{1969_Ellis_et_al}). In this frame, the minimal symmetry of the distribution function ensuring that $j_i = 0$ is preserved by the characteristic system~\eqref{eq_characteristics} is the \emph{reflection symmetry}\footnote{The sign flips, $p_i \mapsto s_i p_i$, that preserve~\eqref{eq_characteristics} are those with $s_1 s_2 s_3 = 1$, and two of them are needed to flip every component of $\bm p$.}
\begin{equation}\label{eq_reflection_symmetry}
    f(t, p_1, p_2, p_3)
    =
    f(t, p_1, - p_2, - p_3)
    =
    f(t, - p_1,- p_2, p_3)
    \,,
\end{equation}
which holds for all times if it holds at $t_0$. As a consequence, $S_{ij}$ is diagonal for all times.

\section{Massless Einstein--Vlasov system with Bianchi \texorpdfstring{VI$_0$}{VI0} symmetry}\label{sec_system_VI0}

In this section, we write the Einstein--Vlasov system for reflection-symmetric Bianchi type VI$_0$ in Hubble-normalized variables. It consists of the evolution equation~\eqref{eq_dt_H} of $H$, the system~\eqref{eq_system_VI0} for the shear and the curvature variables, subject to the Hamiltonian constraint~\eqref{eq_Omega_q_VI0}, and the characteristic equations~\eqref{eq_system_characteristic}, which replace the Vlasov equation. The matter enters~\eqref{eq_system_VI0} only through the stress variables $w_1$ and $\wm$, which are moments of the distribution function along the characteristics. From these equations, we determine the fixed points in~\Cref{sec_fixed_point} and study the stability of the $\GC$ family in~\Cref{sec_main_result,sec_main_result_proof}.

\subsection{\texorpdfstring{($3+1$)}{(3+1)}-equations with Bianchi \texorpdfstring{VI$_0$}{VI0} symmetry}\label{sec_system_VI0_31}

For Bianchi class A symmetry, the standard approach to studying the $(3+1)$-system~\eqref{eq_31_system} is to use the dimensionless Wainwright--Hsu \cite{1989_Wainwright_et_al} variables defined from the diagonal components of the shear $\tensor{\Sigma}{^i_j}$ as
\begin{equation}
    \Sigma_+
    \coloneqq
    - \frac{1}{2} \left( \tensor{\Sigma}{^2_2} + \tensor{\Sigma}{^3_3} \right)
    \,, \qquad
    \Sigma_-
    \coloneqq
    - \frac{1}{2 \sqrt{3}} \left( \tensor{\Sigma}{^2_2} - \tensor{\Sigma}{^3_3} \right)
    \,.
\end{equation}
For Bianchi VI$_0$, we also define similar variables from the metric components and structure constants as
\begin{equation}\label{eq_def_N_pm}
\begin{aligned}
    & N_i
    \coloneqq
    \frac{\hat{n}_i\, g_{ii}}{H \sqrt{\det g}}
    \quad (\text{no summation})
    \,, \\
    & N_+
    \coloneqq
    \frac{1}{2} \left( N_2 + N_3 \right)
    \,, \qquad
    N_-
    \coloneqq
    \frac{1}{2\sqrt{3}} \left( N_2 - N_3 \right)
    \,.
\end{aligned}
\end{equation}
Finally, from the energy-momentum tensor, we define (for $\rho \not=0$)
\begin{equation}\label{eq_def_w_pm}
\begin{aligned}
    & w_i
    \coloneqq
    \frac{\tensor{S}{^i_i}}{\rho}
    \quad (\text{no summation})
    \,, \\
    & w_+
    \coloneqq
    w_2
    +
    w_3
    -
    \frac{1}{3}
    \,, \qquad
    w_-
    \coloneqq
    w_2
    -
    w_3
    \,,
\end{aligned}
\end{equation}
with $\sum_i w_i = 1$ due to $S = \rho$, and where $w_+$ and $\wm$ encode the traceless part of $\tensor{S}{^i_j}$. We work with $w_1$ and $\wm$ rather than $w_+ = 2/3 - w_1$ and $\wm$, since $w_1$ is the energy fraction along the fast direction $\e_1$, which vanishes at the $\GC$ solutions~\eqref{eq_fixed_point_GC}.

Then, with these definitions, the Hamiltonian constraint~\eqref{eq_Hamilton_31} becomes
\begin{equation}\label{eq_Omega_q_VI0}
    \Omega
    =
    1
    -
    \Sigma_+^2
    -
    \Sigma_-^2
    -
    N_-^2
    \,,
\end{equation}
and the trace of the evolution equation~\eqref{eq_dt_kij_31} gives
\begin{equation}\label{eq_dt_H}
    \dprime H
    =
    - H (1 + q)
    \,; \qquad
    q
    \coloneqq
    1
    +
    \Sigma_+^2
    +
    \Sigma_-^2
    -
    N_-^2
    \,.
\end{equation}
Finally, the traceless part of~\eqref{eq_dt_kij_31} gives the reduced system
\begin{subequations}\label{eq_system_VI0}
\begin{align}
 	\dprime{\Sigma}_+
    &=
    - (2 - q)\Sigma_+
    -
    2 N_-^2
    +
    \frac{1}{2}\Omega\left(1 - 3 w_1\right)
	\,, \label{eq_dt_Sigma_p} \\
	\dprime\Sigma_-
    &=
    - (2 - q)\Sigma_-
    -
    2 N_+ N_-
    +
    \frac{\sqrt{3}}{2} \Omega \, \wm
	\,, \label{eq_dt_Sigma_m} \\
	\dprime N_+
    &=
    \left( q + 2 \Sigma_+ \right) N_+
    +
    6 \, \Sigma_- N_-
	\,, \label{eq_dt_N_p} \\
	\dprime N_-
    &=
    \left( q + 2 \Sigma_+ \right) N_-
    +
    2 \, \Sigma_- N_+
	\,. \label{eq_dt_N_m}
\end{align}
\end{subequations}
The matter enters only through $w_1$ and $\wm$, as the energy density has been eliminated by the Hamiltonian constraint \eqref{eq_Omega_q_VI0}. Moreover, since $\Omega \geq 0$, we have
\begin{equation}\label{eq_inequalities_Sigma_pm}
    \Sigma_+^2
    +
    \Sigma_-^2
    +
    N_-^2
    \leq
    1
	\,,
\end{equation}
and from the definitions~\eqref{eq_def_N_pm}, along with $N_2>0$ and $N_3<0$, we obtain
\begin{equation}\label{eq_inequalities_N_pm}
    N_+^2
    <
    3N_-^2
    \,, \qquad
    N_-
    >
    0
    \,.
\end{equation}
Therefore, all variables in \eqref{eq_system_VI0} are bounded.

\begin{remark}\label[remark]{rem_II_vs_VI0}
    In Bianchi type II the analogous matter term is $3\Omega(1 - w_1)/2$, and along the generalized Collins--Stewart (GCS) solution $w_1 \to 1$. The momenta align with $\e_1$, whose stress has been eliminated through the Hamiltonian constraint, so the matter terms are small and an estimate of the decay of $\tensor{S}{^i_j}$ suffices \cite{Barzegar2020IIV}. In Bianchi type VI$_0$, $\e_1$ is the fast direction and the momenta align with $\e_2$ and $\e_3$, precisely the components that remain in \eqref{eq_system_VI0}. The matter terms are then of order one. What has to be controlled is the anisotropy $(w_1, \wm)$ of the stress, not the size of $\tensor{S}{^i_j}$.
\end{remark}

\subsection{Characteristic equations with Bianchi \texorpdfstring{VI$_0$}{VI0} symmetry}\label{sec_characteristics}

For non-tilted Bianchi type VI$_0$, the characteristic equations~\eqref{eq_characteristics} become
\begin{equation}\label{eq_characteristics_VI0}
    \frac{\diff P_1}{\diff t}
    =
    \frac{(g^{22} + g^{33}) P_2 P_3}{\absolg{\bm P}}
    \,, \qquad
    \frac{\diff P_2}{\diff t}
    =
    - \frac{g^{11} P_1 P_3}{\absolg{\bm P}}
    \,, \qquad
    \frac{\diff P_3}{\diff t}
    =
    - \frac{g^{11} P_1 P_2}{\absolg{\bm P}}
    \,.
\end{equation}
\begin{definition}\label[definition]{def_casimir}
The \emph{Casimir function} is $\cas(\bm p) \coloneqq n^{ij} p_i p_j$.
\end{definition}
For Bianchi type VI$_0$, we have $\cas(\bm p) = p_2^2 - p_3^2$.
\begin{lemma}\label[lemma]{lem_casimir}
The Casimir function is constant along the characteristics, i.e., $\cas(\bm P(t)) = \cas(\bm P(t_0))$.
\end{lemma}
\begin{proof}
From~\eqref{eq_characteristics_VI0}, we get $\diff (P_2^2 - P_3^2)/\diff t = 2 P_2\, \diff P_2/\diff t - 2 P_3\, \diff P_3/\diff t = 0$.
\end{proof}
\begin{remark}\label[remark]{rem_P2_P3}
In Bianchi type II only $P_1$ is constant along the characteristics and the pair $(P_2,P_3)$ rotates. In Bianchi type VI$_0$ none of the $P_i$ is constant, but $\cas$ is. Both are instances of the Casimir function $n^{ij} P_i P_j$ of the  Lie algebra of a Bianchi class A group, which is conserved along the characteristics~\eqref{eq_characteristics} for every left-invariant metric, since the momenta satisfy the Lie--Poisson bracket $\{p_i, p_j\} = \tensor{C}{_{ij}^k}\, p_k$~\cite[Equation~(38)]{OkabeMorrisonFriedrichsenShepley2011}, and Casimir functions are conserved by every Hamiltonian flow~\cite[Section~10.2]{MarsdenRatiu1999}. In terms of the Killing vector constants of the motion, it characterizes the spatially homogeneous distributions of \cite{MaartensMaharaj1990}.
\end{remark}

The components $\tensor{S}{^i_j}$, as well as the other terms in their time derivative (see the proof of~\cite[Proposition~4.6]{Barzegar2020IIV}, and~\eqref{eq_dt_w_i} below), are integrals of $f\absolg{\bm p}$ times products of two, three or four of the quantities (see, e.g., \eqref{eq_w_average})
\begin{equation}\label{eq_def_nu}
    \nu_i(t,\bm p) 
    \coloneqq 
    \frac{\sqrt{g^{ii}}\, p_i}{\absolg{\bm p}}
    =
    \frac{ p_i}{\sqrt{g_{ii}}\, \absolg{\bm p}}
    \quad (\text{no summation})
    \,,
\end{equation}
with coefficients depending only on the geometry. By construction, $\nu_i$ is dimensionless and $\sum_i \nu_i^2 = 1$, i.e., $\bm\nu$ is the \emph{normalized momentum}. The shear enters these integrals through $\bar\Sigma \coloneqq \sum_j \tensor{\Sigma}{^j_j}\, \nu_j^2$.
Along the characteristics, they satisfy the following.
\begin{lemma}
\label[lemma]{lem_characteristic_flow}
Along every characteristic, we have
\begin{subequations}\label{eq_system_characteristic}
\begin{align}
    \dprime{(\ln\absolg{\bm P})} 
    &=
    -(1 - \bar\Sigma)
    \,, \label{eq_dt_P} \\
    \dprime{\nu}_1
    &=
    (N_2 - N_3)\, \nu_2\nu_3
    +
    (\tensor{\Sigma}{^1_1} - \bar\Sigma)\, \nu_1
    \,, \label{eq_dt_V1}  \\
    \dprime{\nu}_2
    &=
    N_3 \, \nu_1\nu_3
    +
    (\tensor{\Sigma}{^2_2} - \bar\Sigma)\, \nu_2
    \,, \label{eq_dt_V2}  \\
    \dprime{\nu}_3
    &=
    -N_2\, \nu_1\nu_2
    +
    (\tensor{\Sigma}{^3_3} - \bar\Sigma)\, \nu_3
    \,, \label{eq_dt_V3} 
\end{align}
\end{subequations}
or, equivalently, the last three equations have the form
\begin{equation}
    \nu_i \dprime{\nu}_i 
    =
    \CN_i\, \nu_1\nu_2\nu_3
    +
    (\tensor{\Sigma}{^i_i} - \bar\Sigma)\, \nu_i^2
\quad (\text{no summation})
    \,,
\end{equation}
with $(\CN_1, \CN_2, \CN_3) \coloneqq (N_2 - N_3,\, N_3,\, -N_2)$.
\end{lemma}

\begin{proof}
From \eqref{eq: gevolution} and \eqref{eq: decomposition of kij}, we get
\begin{equation}\label{eq: dt ln gii}
    \p_t \ln \sqrt{g_{ii}} 
    =
    H(1 - \tensor{\Sigma}{^i_i})
    \,.
\end{equation}
From \eqref{eq_characteristics}, we have $P^i\, \diff P_i/\diff t = 0$, because $\tensor{C}{_{ji}^\ell}P^iP^j = 0$. Hence,
\begin{equation*}
    \frac{\diff}{\diff t} \absolg{\bm P}^2
    =
    \sum_i \p_t(g^{ii})P_i^2
    =
    -2H \sum_i (1 - \tensor{\Sigma}{^i_i}) \frac{P_i^2}{g_{ii}},
\end{equation*}
which gives the first equation.  Finally, inserting \eqref{eq_characteristics_VI0} into $\diff\nu_i/\diff t = (\diff P_i/\diff t)/(\sqrt{g_{ii}}\absolg{\bm P}) - \nu_i\, \diff\ln(\sqrt{g_{ii}}\absolg{\bm P})/\diff t$, and using~\eqref{eq_def_N_pm} finishes the proof. \qedhere
\end{proof}

The matter variables are averages with respect to the energy density.
\begin{definition}[Average]\label[definition]{def_average}
The \emph{average} of a function $\varphi$ on momentum space with respect to the energy density is
\begin{equation*}
    \langle \varphi \rangle
    \coloneqq
    \frac{1}{\rho} \int_{\R^3 \setminus \{0\}} f \absolg{\bm p} \, \varphi \, \pmeasure
    \,.
\end{equation*}
\end{definition}

From \eqref{eq_def_nu},~\eqref{eq_def_w_pm} and \eqref{eq_T_components}, we have
\begin{equation}\label{eq_w_average}
    w_i
    =
    \langle \nu_i^2 \rangle
    \,, \qquad
    \langle \bar\Sigma \rangle
    =
    -\Sigma_+
    +
    3 \Sigma_+ w_1
    -
    \sqrt{3} \Sigma_- w_-
    \,.
\end{equation}

\begin{lemma}\label[lemma]{lem_commutation_rule}
Given a momentum space function~$\varphi$, the following commutation rule holds
\begin{align}\label{eq_commut_rule}
    \dprime{\langle \varphi \rangle}
    =
    \langle \dprime \varphi \rangle
    +
    \langle \bar\Sigma \varphi \rangle
    -
    \langle \bar\Sigma \rangle \langle \varphi \rangle
    \,.
\end{align}
\end{lemma}

\begin{proof}
From the conservation of $f(t,\bm p)$ and $\bdiff p_1 \wedge \bdiff p_2 \wedge \bdiff p_3$ along the characteristics, and using \eqref{eq_dt_P} and 
$\dprime{(\ln \sqrt{\det g})} = - k/H  = 3$
(by \eqref{eq: gevolution}), we have
\begin{equation}\label{eq:commruleinter}
\begin{aligned}
    \dprime{\langle \varphi \rangle}
    &=
    \langle \dprime \varphi \rangle
    +
    \left\langle 
        \dprime{
        \left(\ln\absolg{\bm P} - \ln \sqrt{\det g} - \ln \rho\right)}  \varphi
    \right\rangle
    \\
    &=
    \langle \dprime \varphi \rangle
    +
    \langle \bar\Sigma \varphi \rangle
    -
    \left( 4 + \frac{\dprime{\rho}}{\rho}\right) \langle \varphi \rangle
    \,.
\end{aligned}
\end{equation}
Applied to $\varphi = 1$, this yields the continuity equation
\begin{align}\label{eq_dt_rho}
    \dprime\rho
    =
    - \left(4 - \langle \bar\Sigma \rangle\right) \rho
    \,,
\end{align}
and inserting it back into~\eqref{eq:commruleinter} finishes the proof.
\end{proof}

When applied to $\nu_i^2$, and using the characteristic system~\eqref{eq_system_characteristic}, the commutation rule yields
\begin{align}
    \dprime w_i 
    &=
    2\,\CN_i I_3
    +
    2\tensor{\Sigma}{^i_i} \, w_i
    -
    \langle \nu_i^2 \bar\Sigma \rangle
    -
    w_i \langle \bar\Sigma\rangle
    \,, \label{eq_dt_w_i}
\end{align}
where $I_3 \coloneqq \langle \nu_1\nu_2\nu_3 \rangle$. Since $\tensor{S}{^i_i} = \rho\, w_i$, \eqref{eq_dt_rho} and \eqref{eq_dt_w_i} are equivalent to the evolution equation of $\tensor{S}{^i_i}$ in the proof of~\cite[Proposition~4.6]{Barzegar2020IIV}, whose terms $\tensor{Y}{^i_i}$ and $\tensor{Z}{^i_i}$ correspond to $2H\rho\,\CN_i I_3$ and $\rho\langle\nu_i^2\bar\Sigma\rangle$. The terms $\CN_i I_3$ describe the transfer of energy between the axes: as $\sum_i \CN_i = 0$, they only redistribute the energy fractions $w_i$, consistent with $\sum_i w_i = 1$.\footnote{Erratum: In~\cite[Proposition~4.6]{Barzegar2020IIV}, for Bianchi II, the transfer terms $\tensor{Y}{^i_i}$ were stated to vanish for reflection-symmetric data. This holds for $i = 1$, but for $i = 2, 3$ one has $\tensor{Y}{^2_2} = -\tensor{Y}{^3_3} \propto I_3$, which is invariant under the reflection symmetry and does not vanish in general. Since $\tensor{Y}{^2_2} + \tensor{Y}{^3_3} = 0$, the estimates of~\cite{Barzegar2020IIV} remain valid for $\tensor{S}{^2_2} + \tensor{S}{^3_3}$, which also bounds $|\tensor{S}{^2_2} - \tensor{S}{^3_3}|$ because $\tensor{S}{^i_i} \geq 0$. As only these two combinations enter the evolution equations, the conclusions of~\cite{Barzegar2020IIV} are unaffected.}

The conservation of $\cas$ (\Cref{lem_casimir}) provides a moment with a closed evolution equation.
\begin{lemma}\label[lemma]{lem_xi}
Let
\begin{equation}\label{eq_def_xi}
    \xi(t, \bm p)
    \coloneqq
    \left[
        \frac{|\cas(\bm p)|}{H \sqrt{\det g} \, \absolg{\bm p}^2}
    \right]^{1/2}
\,.
\end{equation}
Then,
\begin{equation}\label{eq_xi_N}
    \xi^2
    =
    \big| N_2 \nu_2^2 + N_3 \nu_3^2 \big|
    \,,
\end{equation}
$0 \leq \xi \leq 12^{1/4}$, and, along every characteristic,
\begin{equation}\label{eq_dt_xi_char}
    \dprime \xi
    =
    \left( \frac{q}{2} - \bar\Sigma \right) \xi
    \,.
\end{equation}
Moreover, $\Xi \coloneqq \langle \xi \rangle$ satisfies
\begin{equation}\label{eq_dt_xi}
    \dprime{\Xi}
    =
    \left( \frac{q}{2} - \langle \bar\Sigma \rangle \right) \Xi
    \,.
\end{equation}
\end{lemma}
\begin{proof}
Combining~\eqref{eq_def_N_pm} and~\eqref{eq_def_nu} gives~\eqref{eq_xi_N}, and hence the bound, as $\nu_2^2 + \nu_3^2 \leq 1$ and $N_2, |N_3| < 2\sqrt{3}$ by~\eqref{eq_inequalities_Sigma_pm} and~\eqref{eq_inequalities_N_pm}. The conservation of $\cas$ (\Cref{lem_casimir}), \eqref{eq_dt_H}, \eqref{eq_dt_P} and $\dprime{(\ln \sqrt{\det g})} = 3$ give~\eqref{eq_dt_xi_char}, and the commutation rule~\eqref{eq_commut_rule} yields~\eqref{eq_dt_xi}.
\end{proof}

\section{Main results}\label{Sec: results}

\subsection{Fixed points of the non-tilted Einstein--Vlasov system with Bianchi \texorpdfstring{VI$_0$}{VI0} symmetry}\label{sec_fixed_point}

\begin{proposition}\label[proposition]{prop: GC}
Any fixed point of the system~\eqref{eq_system_VI0} compatible with massless Vlasov matter with reflection symmetry belongs to one of two disconnected families:
\begin{enumerate}[label=(\textit{\roman*})]
    \item the \emph{Collins radiation solution} (a single fixed point): 
\begin{align}\label{eq_Collins_radiation}
\begin{aligned}
    H
    &=
    \frac12 t^{-1}
\,, \qquad
    &    \Omega
    &=
    \frac12
\,, \qquad
    &    q
    &=
    1
\,, \qquad
    &   w_1
    &=
    \frac13
\,, \qquad
    &    w_-
    &=
    0
\,, \\
    \Sigma_+
    &=
    - \frac12
\,, \qquad
    &    \Sigma_-
    &=
    0
\,, \qquad
    &   N_+
    &=
    0
\,, \qquad
    &   N_-
    &=
    \frac12
\,,
\end{aligned}
\end{align}
where the spatial metric is given by
\begin{equation}\label{eq_Collins_metric}
    \mathfrak{g}(t)
    =
    \diag \big( \mathfrak{a}_1 t^2 \,, \, \mathfrak{a}_2 t^{1/2} \,, \, \mathfrak{a}_3 t^{1/2} \big)
    \,,
\end{equation}
with $\mathfrak{a}_1 = 16/3$ and $\mathfrak{a}_2/\mathfrak{a}_3 = 1$. The normalized momenta of all particles are the four vectors $\bm\nu = (s_1, s_2, s_3)/\sqrt{3}$, $s_i = \pm 1$, $s_1 s_2 s_3 = 1$, each carrying one fourth of the energy density.
    \item a one-parameter family of fixed points, parametrized by $w_-$, and which we call \emph{generalized Collins solutions}:
\begin{align}\label{eq_fixed_point_GC}
\begin{aligned}
    H
    &=
    \frac59 t^{-1}
\,, \quad
    &   \Omega
    &=
    \frac{12}{25}
\,, \quad
    &   q
    &=
    \frac45
\,, \quad
    &   w_1
    &=
    0
\,, \quad
    &   w_-
    &\in
    [-1, 1]
\,, \\
    \Sigma_+
    &=
    - \frac25
\,, \quad
    &   \Sigma_-
    &=
    0
\,, \quad
    &   N_+
    &=
    \frac{\sqrt{3}}{5} \wm
\,, \quad
    &   N_-
    &=
    \frac35
\,,
\end{aligned}
\end{align}
where the spatial metric is given by
\begin{equation}\label{eq_GC_metric}
    \mathfrak{g}(t)
    =
    \diag \big( \mathfrak{a}_1 t^2 \,, \, \mathfrak{a}_2 t^{2/3} \,, \, \mathfrak{a}_3 t^{2/3} \big)
    \,,
\end{equation}
with $\mathfrak{a}_1 = 27/(9 - w_-^2)$ and $\mathfrak{a}_2/\mathfrak{a}_3 = (3 + \wm )/(3 - \wm)$. All particles move along the axes $\pm\e_2$ and $\pm\e_3$, i.e., $\bm\nu = (0, \pm 1, 0)$ or $\bm\nu = (0, 0, \pm 1)$, each of $\pm\e_2$ carrying the energy fraction $(1 + \wm)/4$ and each of $\pm\e_3$ the energy fraction $(1 - \wm)/4$.
\end{enumerate}
\end{proposition}

\begin{remark}\label[remark]{rem:someremarks_fixedpoint}
    The following observations are in order:
    \begin{enumerate}[label=(\textit{\roman*})]
        \item The $\GC$ family does not seem to appear in the literature.
        \item The Collins radiation solution involves a perfect fluid. In contrast, for the generalized Collins solution, the anisotropic stress never vanishes for any value of $\wm$, and the matter is never a perfect fluid. Hence, no barotropic index exists in the usual sense. To compare with perfect-fluid models, we use the effective barotropic index $\geff \coloneqq 2(1+q)/3$ of~\cite{ColeyHervikLim2006}, i.e., the value of $\upgamma$ of the flat FLRW model with the same deceleration parameter. At a fixed point, $\geff$ is also the energy-loss rate $-\dprime\rho/(3\rho)$, since $-\dprime\rho/(3\rho) = \geff - \dprime\Omega/(3\Omega)$ by~\eqref{eq_dt_H}. For the GC solution, $\geff = 6/5$, which differs from the radiative perfect fluid value $4/3$.
        \item The system~\eqref{eq_system_VI0} alone leaves $w_1$ and $\wm$ free (\Cref{proof_fixed_points}). They are fixed by the Vlasov equation: at a fixed point of~\eqref{eq_system_VI0}, the energy is carried by particles whose normalized momenta $\bm\nu$ are fixed points of~\eqref{eq_system_characteristic}, which describes the motion of the particles.
        \item In both cases, $f$ is supported on finitely many rays, i.e., the matter consists of null dust streams and $f$ is a measure. A distribution function $f(t, \cdot) \in L^1$ can therefore approach these fixed points only asymptotically.
    \end{enumerate}

\end{remark}

The proof is given in \Cref{proof_fixed_points}.

\subsection{Future stability of the generalized Collins solutions}\label{sec_main_result}

By \Cref{prop: GC}, at $\GC$, every momentum lies on one of the axes $\pm\e_2$, $\pm\e_3$, i.e., its normalized momentum $\bm\nu$ from~\eqref{eq_def_nu} satisfies $\nu_1 = 0$ and $\nu_2\nu_3 = 0$. We measure the distance from this configuration as follows.

\begin{definition}\label[definition]{def_psi}
For $\bm p \in \R^3 \setminus \{0\}$, we define
\begin{equation}\label{eq_def_psi}
    \psi(t, \bm p)
    \coloneqq
    \nu_1^2
    +
    \nu_2^2 \nu_3^2
    \,,
\end{equation}
and $\Psi \coloneqq \langle \psi \rangle = w_1 + I_4$, where $I_4 \coloneqq \langle \nu_2^2 \nu_3^2 \rangle$.
\end{definition}
We have $0 \leq \psi \leq 1$, and $\psi = 0$ exactly on the axes $\pm\e_2$, $\pm\e_3$. Hence, $\Psi$ is small if and only if most of the energy is carried by momenta close to these axes, i.e., close to the $\GC$ configuration. Moreover, $\nu_1^2 \leq \psi$, $\nu_2^2\nu_3^2 \leq \psi$ and $|\nu_1\nu_2\nu_3| \leq \psi/2$, so that $w_1 \leq \Psi$, $I_4 \leq \Psi$ and $\absol{I_3} \leq \Psi/2$.

For intuition, \Cref{fig_sphere} shows the unit sphere of the normalized momenta $\bm\nu$, see~\eqref{eq_def_nu}. The set $\{\cas = 0\}$, i.e., the two planes $p_2 = \pm p_3$, meets it in two great circles through $\pm\e_1$, which divide it into four regions, each containing one of the axes $\pm\e_2$, $\pm\e_3$. By \Cref{lem_casimir}, the set $\{\cas = 0\}$ and each of the four regions are invariant. On $\{\cas = 0\}$, we have $\xi = 0$, with $\xi$ from \Cref{lem_xi}, whereas $\xi$ is bounded away from zero close to the axes $\pm\e_2$, $\pm\e_3$. Thus, $\psi$ measures the distance from the axes, and $\xi$ the distance from $\{\cas = 0\}$.

\begin{figure}[t]
\centering
\input{fig_sphere_tikz.tex}
\caption{The unit sphere of the normalized momenta $\bm\nu$, drawn for $\wm = 0$ (for other $\wm$, the red circles are tilted, and the picture is otherwise the same). Red: the set $\{\cas = 0\}$, i.e., the two planes $p_2 = \pm p_3$, which meet the sphere in two great circles through $\pm\e_1$. (a) Initial data: in \Cref{thm_A}, most of the energy is carried by momenta close to $\pm\e_2$, $\pm\e_3$ (dark); in \Cref{thm_B}, in addition, $\supp f_0$ does not meet $\{\cas = 0\}$, so that it lies in a region $\{\xi \geq \delta\}$ for some $\delta > 0$ (light; it may extend far from the axes), away from the red circles. (b) Characteristics at $\GC(0)$, one starting in the light region of (a) and one close to $\{\cas = 0\}$. Both spiral into $\pm\e_2$ or $\pm\e_3$, where the matter of $\GC(\wm)$ is concentrated (blue); the second one first moves along $\{\cas = 0\}$. (c) The four beams of the Collins radiation solution (orange) lie on $\{\cas = 0\}$.}
\label{fig_sphere}
\end{figure}

\begin{mainthm}\label{thm_A}
Consider $C^\infty$ initial data $(g(t_0), k(t_0), f_0)$ at $t_0 = 5/[9 H(t_0)]$ for the non-tilted massless Einstein--Vlasov system with Bianchi type VI$_0$ symmetry, i.e., \eqref{eq_Omega_q_VI0}--\eqref{eq_system_VI0} and~\eqref{eq_system_characteristic}. Assume that $f_0 \geq 0$ has compact support in $\R^3 \setminus \{0\}$ and that
\begin{equation*}
    \left| \Sigma_+(t_0) + \frac{2}{5} \right|
    +
    \left| \Sigma_- (t_0) \right|
    +
    \left| N_-(t_0) - \frac{3}{5} \right|
    +
    \left| N_+(t_0) - \frac{\sqrt{3}}{5}\wm(t_0) \right|
    +
    \Psi(t_0)
    \leq
    \varepsilon
\end{equation*}
for sufficiently small $\varepsilon > 0$. Then, there exists $\wm^{\infty} \in [-1,1]$ such that
\begin{equation}\label{eq_rates_A}
\begin{aligned}
    \Sigma_+
    +
    \frac{2}{5}
    &=
    \mathcal{O} \big(t^{-1/3} \big)
    \,, &\qquad
    \Sigma_-
    &=
    \mathcal{O} \big(t^{-1/3} \big)
    \,, \\
    N_-
    -
    \frac{3}{5}
    &=
    \mathcal{O} \big(t^{-1/3} \big)
    \,, &\qquad
    N_+
    -
    \frac{\sqrt{3}}{5}\wm^{\infty}
    &=
    \mathcal{O} \big(t^{-1/3} \big)
    \,, \\
    \wm
    -
    \wm^{\infty}
    &=
    \mathcal{O} \big(t^{-1/3} \big)
    \,, &\qquad
    \Psi
    &=
    \mathcal{O} \big(t^{-2/3} \big)
    \,,
\end{aligned}
\end{equation}
for large time $t$. In particular, $w_1 = \mathcal{O}(t^{-2/3})$. Moreover, $|\wm^{\infty} - \wm(t_0)| \leq C\varepsilon$,
\begin{equation*}
    H
    =
    \frac{5}{9} t^{-1}\left[1 + \mathcal{O}\big(t^{-1/3}\big)\right]
    \,,
\end{equation*}
and
\begin{equation*}
    g(t)
    =
    \mathfrak{g}(t) \left[ 1 + \mathcal{O}\big(t^{-1/3}\big) \right]
    \,,
\end{equation*}
where $\mathfrak{g}$ is given in~\eqref{eq_GC_metric} with $\wm = \wm^{\infty}$. The rate $t^{-1/3}$ is sharp.
\end{mainthm}

\begin{mainthm}\label{thm_B}
    Assume, in addition to the assumptions of \Cref{thm_A}, that $\cas \neq 0$ on $\supp f_0$, i.e., that $\supp f_0$ does not meet the set $\{\cas = 0\}$. Then, $\psi = \mathcal{O}(t^{-2/3})$ uniformly on $\supp f(t, \cdot)$, i.e., the normalized momentum $\bm\nu$ of every particle in the support converges to one of the axes $\pm\e_2$, $\pm\e_3$, whereas \Cref{thm_A} gives the convergence only for the energy-weighted average $\Psi$.
\end{mainthm}

The proofs are given in \Cref{sec_proof_attractor}.

\begin{corollary}\label[corollary]{cor: symmetric}
Under the assumptions of \Cref{thm_A}, if, in addition, the data are invariant under the automorphism $\e_2 \leftrightarrow \e_3$, i.e., $g_{22} = g_{33}$, $k_{22} = k_{33}$ and $f_0(p_1,p_2,p_3) = f_0(p_1,p_3,p_2)$ at~$t_0$, then $\Sigma_- \equiv N_+ \equiv \wm \equiv 0$. The solution converges to $\GC(0)$, which is an isolated fixed point within this class.
\end{corollary}
\begin{remark}\label[remark]{rem_main}
    We note the following.
    \begin{enumerate}[label=(\textit{\roman*})]
    \item In \Cref{thm_A}, a small fraction of the energy may be carried by momenta anywhere on the sphere, e.g., close to the axes $\pm\e_1$, which are fixed points of~\eqref{eq_system_characteristic}, or close to the set $\{\cas = 0\}$. \Cref{thm_B} applies in particular if every momentum in $\supp f_0$ is close to one of the axes $\pm\e_2$, $\pm\e_3$, since then $\Psi$ is small and $\cas \neq 0$ on $\supp f_0$, but it also allows momenta close to $\{\cas = 0\}$, as long as $\supp f_0$ does not meet this set.
    \item The assumption of \Cref{thm_B} cannot be dropped: $\{\cas = 0\}$ is invariant and $\psi$ is bounded away from zero on it, so if $\cas$ vanishes somewhere on $\supp f_0$, then $\sup_{\supp f(t, \cdot)} \psi$ does not tend to zero, although $\Psi \to 0$ by \Cref{thm_A}.
    \item The constants in~\eqref{eq_rates_A} for the geometric variables and for $\wm - \wm^\infty$ are bounded by $C\varepsilon$, whereas the constant in $\Psi = \mathcal{O}(t^{-2/3})$ depends on $\langle \xi^{-2/3} \rangle(t_0)$, i.e., on the energy close to $\{\cas = 0\}$, which may be large even if $\Psi(t_0)$ is small, since the particles close to $\{\cas = 0\}$ reach the axes only after a long time. In terms of $\Psi(t_0)$ only, \eqref{eq_Psi_a} gives the slower rate $\Psi(t) \leq C\, \Psi(t_0)\, (t/t_0)^{-2/5}$ (see the discussion after \Cref{prop_decay}).
\end{enumerate}
\end{remark}

\subsection{The Collins radiation solution}\label{sec_discussion_Collins_radiation}

\begin{proposition}\label[proposition]{prop: Collins}
A solution of the non-tilted massless Einstein--Vlasov system with Bianchi type VI$_0$ symmetry can converge to the Collins radiation solution~\eqref{eq_Collins_radiation} only if $\cas = 0$ on $\supp f(t_0, \cdot)$.
\end{proposition}
\begin{proof}
If the solution converges to~\eqref{eq_Collins_radiation}, then $q \to 1$ and, by~\eqref{eq_w_average}, $\langle \bar\Sigma \rangle \to 0$. \Cref{lem_xi} gives
\begin{equation*}
    \Xi(\tau)
    =
    \Xi(\tau_0)\,
    e^{\int_{\tau_0}^{\tau} ( q/2 - \langle \bar\Sigma \rangle ) \diff\tilde\tau}
    \,,
\end{equation*}
where the integrand tends to $1/2$. As $\Xi$ is bounded, $\Xi(\tau_0) = 0$, i.e., $\xi = 0$ on $\supp f(t_0, \cdot)$, which is equivalent to $\cas = 0$.
\end{proof}
The condition $\cas = 0$ on $\supp f(t_0, \cdot)$ is not generic: for $f_0 \neq 0$, it requires $f_0$ to be a measure concentrated on the two planes $p_2 = \pm p_3$. In particular, no solution with a smooth distribution function $f_0 \neq 0$ converges to the Collins radiation solution, and neither does any perturbation of the Collins configuration of \Cref{prop: GC} with $|\nu_2| \neq |\nu_3|$ on a part of the support. This explains the obstruction met in~\cite[Remark 4.7]{Barzegar2020IIV}, in the discussion of the Bianchi type VI$_0$ case, when the Collins radiation solution is taken as the target for the attractor. More generally, the same argument shows that, unless $\cas = 0$ on $\supp f(t_0, \cdot)$, a solution can only converge to a fixed point at which $q/2 - \langle \bar\Sigma \rangle = -3\Sigma_+ w_1$ vanishes, i.e., to a member of the $\GC$ family.

\subsection{Comparison with tilted perfect fluids} 
\label{sec_perfect_fluid_attractor}

The Collins solution is not the late-time state of tilted radiation fluids either, as we now discuss.

A \emph{$\upgamma$-law perfect fluid} is characterized by an energy-momentum tensor of the form $\bm T = \upgamma\, \varrho\, \bm u \otimes \bm u + (\upgamma - 1)\, \varrho\, \sfg$, where $\bm u$ is the fluid four-velocity, normalized by $\sfg(\bm u, \bm u) = -1$, and $\varrho \coloneqq \bm T(\bm u, \bm u)$ is the energy density measured by an observer comoving with the fluid. Its pressure is $(\upgamma-1)\varrho$, and the equation-of-state parameter $\upgamma$ is assumed constant. Throughout this section, perfect fluids will always be $\upgamma$-law perfect fluids.

Radiation corresponds to $\upgamma = 4/3$ and dust to $\upgamma = 1$. The fluid is said to be \emph{non-tilted} if $\bm u = \e_0$, i.e., if it is orthogonal to the surfaces of homogeneity, and \emph{tilted} otherwise, in which case $\bm u$ and $\e_0$ are related by a Lorentz boost with velocity $V \in [0,1)$ (cf.~\cite{EllisWainwright}). The case $V = 1$ is called \emph{extremely tilted}, and the fluid moves at the speed of light.

For a non-tilted perfect fluid with $2/3 < \upgamma < 2$, the future attractor of the Bianchi VI$_0$ models is the \emph{Collins solution} \cite{Collins71} (see also \cite[Section~6.2.1]{EllisWainwright}):
\begin{equation}\label{eq_Collins_gamma}
\begin{aligned}
    H
    &=
    \frac{2}{3\upgamma} t^{-1}
    \,, &\qquad
    \Omega 
    &=
    \frac{3}{4}(2-\upgamma)
    \,, &\qquad
    q 
    &=
    \frac{1}{2}(3\upgamma - 2)
    \,, \\
    \Sigma_+
    &=
    -\frac{1}{4}(3\upgamma - 2)
    \,, &\qquad
    \Sigma_-
    &=
    N_+
    =
    0
    \,, &\qquad
    N_-^2 
    &=
    \frac{3}{16}(3\upgamma-2)(2-\upgamma)
    \,.
\end{aligned}
\end{equation}
For radiation, it is the solution~\eqref{eq_Collins_radiation}.

Once the fluid is allowed to tilt, the picture changes \cite{Hervik2004VI0}. The Collins solution is the future attractor of tilted perfect-fluid Bianchi VI$_0$ models only for $2/3 < \upgamma < 6/5$. 
For $6/5 < \upgamma < 2$, and in particular for radiation, the attractor is an extremely tilted fixed point, denoted $\mathcal{E}_2(\mathrm{VI}_0)$ in \cite{Hervik2004VI0} (we discuss the case $\upgamma = 6/5$ in~\Cref{rem_gamma_6_5}). There, the matter is a single stream of \emph{null dust} in the direction $\pm \e_2$ or $\pm \e_3$, i.e., its energy-momentum tensor is $\bm T = \rho\, \bm\ell \otimes \bm\ell$ for a null vector $\bm\ell$, and the values of the variables do not depend on $\upgamma$.

For massless Vlasov matter, we have $\absolg{\bm j} \leq \rho$ by \eqref{eq_T_components}, with equality, i.e., a single null stream, precisely when all momenta are parallel. The reflection-symmetric case realizes the lower extreme $\bm j = \bm 0$, and no single stream of dust is possible. Instead, by the reflection symmetry, the matter of the $\GC$ solutions consists of four null streams along $\pm\e_2$ and $\pm\e_3$, whose tilts cancel in pairs (\Cref{prop: GC}). Moreover, the $\GC$ solution and $\mathcal{E}_2(\mathrm{VI}_0)$ have the same diagonal shear $\Sigma_+ = -2/5$, $\Sigma_- = 0$ and the same deceleration parameter $q = 4/5$, hence the same Hubble parameter $H = 5t^{-1}/9$.

In these respects, $\GC$ plays the same role for reflection-symmetric massless Vlasov matter as $\mathcal{E}_2(\mathrm{VI}_0)$ does for tilted perfect fluids: in both cases, the matter leaves the isotropic Collins configuration and concentrates into null-dust streams along the slowly expanding directions.

For two non-interacting tilted fluids, both become extremely tilted for $\upgamma > 6/5$~\cite{ColeyHervik2004}, with aligned tilts at the attractor. Since Vlasov matter consists of non-interacting streams, this suggests that, without reflection symmetry, i.e., if tilt is allowed, the late-time state might be a single null stream, as for $\mathcal{E}_2(\mathrm{VI}_0)$. The reflection symmetry prevents this by forcing the streams to come in counter-propagating pairs.

\begin{remark}\label[remark]{rem_gamma_6_5}
    For $\upgamma = 6/5$, there is a one-parameter family of fixed points (which may be parametrized by the tilt $V \in [0,1]$), denoted $\mathcal{L}(\mathrm{VI}_0)$ in~\cite{Hervik2004VI0}, joining the Collins point ($V = 0$) to the extremely tilted point $\mathcal{E}_2(\mathrm{VI}_0)$ ($V = 1$). As for $\mathcal{E}_2(\mathrm{VI}_0)$, all the members of $\mathcal{L}(\mathrm{VI}_0)$ have $\Sigma_+ = -2/5$ and $q = 4/5$. Interestingly, $\upgamma = 6/5$ is precisely the effective barotropic index $\geff = 6/5$ of the GC solution (see \Cref{rem:someremarks_fixedpoint}): both have $q = 4/5$.
\end{remark}

\begin{remark}
    As in Bianchi~VI$_0$, the attractor of reflection-symmetric massless Vlasov matter in Bianchi~II is not the radiation perfect fluid solution, namely the Collins--Stewart (CS) solution, but the generalized Collins--Stewart (GCS) solution~\cite{CalogeroHeinzle2011, Barzegar2020IIV}, which has anisotropic stress and the same deceleration parameter $q = 4/5$ as $\GC$. The correspondence between $\GC$ and $\mathcal{E}_2(\mathrm{VI}_0)$ has, however, no analog in Bianchi~II. For tilted perfect fluids, the extremely tilted fixed point $\mathcal{E}(\mathrm{II})$ has $q = 4/3$ for all $\upgamma$, hence an expansion different from that of GCS, and is the attractor only for $\upgamma > 14/9$. For $10/7 < \upgamma < 14/9$, the attractor is the intermediately tilted solution $\mathcal{H}(\mathrm{II})$~\cite{Hervik2004VI0}. For radiation, $\upgamma = 4/3 < 10/7$, the attractor of tilted fluids remains the non-tilted CS solution. That GCS has no perfect-fluid counterpart can be understood from its normalized momenta: they align with $\e_1$ (\Cref{rem_II_vs_VI0}), along which the momentum constraint forbids any tilt, since $j_1 \propto (\hat n_2 g_{22} - \hat n_3 g_{33})\, \tensor{\Sigma}{^2_3} = 0$ and $\hat n_2 = \hat n_3 = 0$ in Bianchi II. A tilted fluid can therefore only tilt in the $(\e_2, \e_3)$-plane, whereas Vlasov matter concentrates along $\e_1$ through counter-propagating streams, with vanishing total tilt.
\end{remark}

\section{Proof of the main results} \label{sec_main_result_proof}

\subsection{Classification of the fixed points}
\label{proof_fixed_points}

\para{Fixed points of the system~\eqref{eq_system_VI0}} At a fixed point, by definition, $\dprime{\Sigma}_\pm = \dprime{N}_\pm = 0$. Equations~\eqref{eq_dt_N_p} and~\eqref{eq_dt_N_m}, together with~\eqref{eq_inequalities_N_pm}, give $\Sigma_- = 0$ and $q = -2\Sigma_+$. Hence, $N_- = 1 + \Sigma_+$ by~\eqref{eq_dt_H}, \eqref{eq_inequalities_Sigma_pm} and~\eqref{eq_inequalities_N_pm}, and~\eqref{eq_Omega_q_VI0} gives $\Omega = -2\Sigma_+ (1 + \Sigma_+)$. If $\Omega = 0$, then $\tensor{S}{^i_j} = 0$, since it is positive semi-definite with trace $\rho = 0$, and $\Sigma_+ = 0$, $N_- = 1$, so that~\eqref{eq_dt_Sigma_p} gives $\dprime{\Sigma}_+ = -2 \neq 0$. Hence, $\Omega > 0$, and~\eqref{eq_dt_Sigma_p} and~\eqref{eq_dt_Sigma_m} imply that $w_1$ and $\wm$ are constant and give
\begin{equation}\label{eq_fixed_point_proof}
\begin{aligned}
    \Omega
    &=
    \frac{12 (1 - w_1) }{(3 w_1 - 5)^2 }
    \,, \qquad
    &   q
    &=
    \frac{4}{5 - 3 w_1}
    \,, \qquad
    &   \Sigma_+
    &=
    -\frac{2}{5 - 3 w_1}
    \,, \qquad
    &   \Sigma_-
    &=
    0
    \,, \\
    N_+
    &=
    \frac{\sqrt{3} \wm}{5 - 3 w_1}
    \,, \qquad
    &   N_-
    &=
    \frac{3(1 - w_1)}{5 - 3 w_1}
    \,,
\end{aligned}
\end{equation}
and we have $H = t^{-1} (5 - 3 w_1) / [3 (3 - w_1)]$ by integrating \eqref{eq_dt_H} and setting the Big-Bang time at $t=0$. Note that $\geff = 2(3-w_1) / (5-3 w_1)$. Using the expressions~\eqref{eq_def_N_pm} for $N_i$ in terms of the metric components, the spatial metric takes the form
\begin{equation}\label{eq_GC_metric_proof}
    \mathfrak{g}(t)
    =
    \diag \big( \mathfrak{a}_1 t^2 \,, \, \mathfrak{a}_2 t^{\tfrac{2\left(1 - w_1\right)}{3 - w_1}} \,, \, \mathfrak{a}_3 t^{\tfrac{2\left(1 - w_1\right)}{3 - w_1}} \big)
    \,,
\end{equation}
with
\begin{equation*}
    \mathfrak{a}_1
    =
    \frac{3 \left(3 - w_1 \right)^2}{9 \left( 1- w_1 \right)^2 - w_-^2}
    \,, \qquad
    \frac{\mathfrak{a}_2}{\mathfrak{a}_3}
    =
    \frac{3 \left(1-w_1\right) + \wm}{3 \left(1-w_1\right) - \wm}
    \,.
\end{equation*}

Without the Vlasov equation, the self-similar solutions~\eqref{eq_GC_metric_proof} form a two-parameter family, parametrized by the anisotropy $(w_1, \wm)$ of the stress. The Collins radiation solution is its member with isotropic stress, $(w_1, \wm) = (1/3, 0)$, and the $\GC$ solutions are its members with $w_1 = 0$, in analogy with the generalized Collins--Stewart solutions of Bianchi type II~\cite{CalogeroHeinzle2011}.

\para{Constraints from the Vlasov equation} At a fixed point, \eqref{eq_dt_w_i} only relates the constant $w_i$ to higher moments such as $I_3$, which might depend on time. The constraints come instead from \Cref{lem_xi}. At a fixed point, $q = -2\Sigma_+$, $\Sigma_- = 0$ and~\eqref{eq_w_average} give $q/2 - \langle \bar\Sigma \rangle = -3\Sigma_+ w_1$, so that, by~\eqref{eq_dt_xi},
\begin{equation*}
    \dprime{\Xi}
    =
    -3\Sigma_+ w_1 \Xi
    \,,
\end{equation*}
where $-3\Sigma_+ w_1 \geq 0$ is constant. As the solution stays at the fixed point for all $t \geq t_0$, i.e., for $\tau \to \infty$, $\Sigma_+ \not=0$ by $\Omega > 0$, and $\Xi$ is bounded, either $w_1 = 0$ or $\Xi = 0$.

\para{Case $w_1 = 0$} Then, $\nu_1 = 0$ on $\supp f$ at all times, hence $\nu_1 = \dprime{\nu}_1 = 0$ along every characteristic. Then,~\eqref{eq_dt_V1} gives $(N_2 - N_3)\, \nu_2 \nu_3 = 0$, hence $\nu_2 \nu_3 = 0$, as $N_2 - N_3 = 2\sqrt{3}\, N_- > 0$. Together with $\sum_i \nu_i^2 = 1$, this gives $\bm\nu = (0, \pm 1, 0)$ or $\bm\nu = (0, 0, \pm 1)$. Each pair $\{(0, 1, 0), (0, -1, 0)\}$ and $\{(0, 0, 1), (0, 0, -1)\}$ forms an orbit of the reflection symmetry~\eqref{eq_reflection_symmetry}, so that the two directions of each pair carry the same energy. The two pairs are not related by the reflection symmetry, so that $\wm$ is free. This is the $\GC$ family~\eqref{eq_fixed_point_GC}.

\para{Case $\Xi = 0$} Then, $N_2 \nu_2^2 + N_3 \nu_3^2 = 0$ on $\supp f$ by~\eqref{eq_xi_N}, i.e., $\cas = 0$. Averaging and using~\eqref{eq_fixed_point_proof} gives $N_2 w_2 + N_3 w_3 = N_+ (1 - w_1) + \sqrt{3} N_- \wm = 4\sqrt{3}(1 - w_1)\wm/(5 - 3w_1) = 0$, hence, using $w_1 < 1$, we get $\wm = 0$, $N_+ = 0$, $N_2 = -N_3$, and $\nu_2 = s\, \nu_3$ along every characteristic, with $s = \pm 1$ constant (we set $s = 1$ at $\pm\e_1$). Let $\tilde\nu_1 \coloneqq \operatorname{sign}(\nu_2\nu_3)\, \nu_1$ where $\nu_2\nu_3 \neq 0$, i.e., $\tilde\nu_1 = s\, \nu_1$. Using $\bar\Sigma = -\Sigma_+ + 3\Sigma_+ \nu_1^2$, which follows from $\Sigma_- = 0$, together with $N_2 - N_3 = 2\sqrt{3}\, N_-$ and $\nu_2 \nu_3 = s\,(1 - \nu_1^2)/2$, we obtain from~\eqref{eq_dt_V1}
\begin{equation*}
    \dprime{\tilde\nu}_1
    =
    3\Sigma_+ \left(1 - \tilde\nu_1^2\right) \left(\tilde\nu_1 - \tilde\nu_*\right)
    \,; \qquad
    \tilde\nu_*
    \coloneqq
    \frac{\sqrt{N_2 |N_3|}}{-3\Sigma_+}
    \,,
\end{equation*}
where $\tilde\nu_* = -N_-/(\sqrt{3}\, \Sigma_+) = \sqrt{3}(1 - w_1)/2$ by $N_2 = |N_3| = \sqrt{3}\, N_-$ and~\eqref{eq_fixed_point_proof}. Using $\nu_1 \nu_2 \nu_3 = \tilde\nu_1 (1 - \tilde\nu_1^2)/2$ and $\sqrt{3} N_- = -3\Sigma_+ \tilde\nu_*$, the commutation rule~\eqref{eq_commut_rule} applied to $\tilde\nu_1$, and~\eqref{eq_dt_w_i} for $i = 1$, give
\begin{align*}
    \dprime{\langle \tilde\nu_1 \rangle}
    &=
    3\Sigma_+ \left(1 - w_1\right) \left( \langle \tilde\nu_1 \rangle - \tilde\nu_* \right)
    \,, \\
    0
    =
    \dprime w_1
    &=
    3\Sigma_+ \left[ \left\langle \left(1 - \tilde\nu_1^2\right) \left(\tilde\nu_1 - \tilde\nu_*\right)^2 \right\rangle - \left(1 - w_1\right) \left(\tilde\nu_*^2 - w_1\right) \right]
    \,.
\end{align*}
The first equation gives $\langle \tilde\nu_1 \rangle \to \tilde\nu_*$ as $\tau \to \infty$, hence $\tilde\nu_*^2 \leq w_1$, since $\langle \tilde\nu_1 \rangle^2 \leq \langle \tilde\nu_1^2 \rangle = w_1$. Therefore, the two terms in the brackets of the second equation are nonnegative, as $w_1 < 1$, and hence they vanish. That is, $w_1 = \tilde\nu_*^2 = 3(1 - w_1)^2/4$, whose only solution in $[0, 1)$ is $w_1 = 1/3$, and $\langle (1 - \tilde\nu_1^2)(\tilde\nu_1 - \tilde\nu_*)^2 \rangle = 0$, i.e., $\tilde\nu_1 \in \{-1, 1, \tilde\nu_*\}$ on $\supp f$. Since $\langle \tilde\nu_1^2 \rangle = \tilde\nu_*^2 < 1$, the values $\tilde\nu_1 = \pm 1$ carry no energy, so that $\tilde\nu_1 = \tilde\nu_* = 1/\sqrt{3}$ on $\supp f$: $\nu_1^2 = \nu_2^2 = \nu_3^2 = 1/3$ with $\operatorname{sign}\nu_1 = s = \operatorname{sign}(\nu_2 \nu_3)$, i.e., $\nu_1 \nu_2 \nu_3 > 0$. These four vectors form a single orbit of the reflection symmetry~\eqref{eq_reflection_symmetry}, so that each carries one fourth of the energy density. This is the Collins radiation solution~\eqref{eq_Collins_radiation}.

\para{Converse} These configurations are invariant under the characteristic flow and give constant $w_1$ and $\wm$. At the $\GC$ fixed point, the four axes $\pm\e_2$, $\pm\e_3$ are fixed points of~\eqref{eq_system_characteristic}, at which $\bar\Sigma = \tensor{\Sigma}{^2_2} = \tensor{\Sigma}{^3_3} = -\Sigma_+$. By~\eqref{eq_dt_P}, all particles lose energy at the same rate, so that $w_1 = 0$ and $\wm$ are constant, for every $\wm \in [-1, 1]$. At the Collins radiation fixed point, the four vectors $\bm\nu = (s_1, s_2, s_3)/\sqrt{3}$, $s_1 s_2 s_3 = 1$, are fixed points of~\eqref{eq_system_characteristic}, at which $\bar\Sigma = 0$, so that $w_1 = 1/3$ and $\wm = 0$ are constant.

This finishes the proof of \Cref{prop: GC}.

\subsection{Proof of the stability of the generalized Collins solutions}
\label{sec_proof_attractor}

In this section we prove \Cref{thm_A,thm_B} and \Cref{cor: symmetric}. Throughout this section, we suspend the summation convention. Moreover, $C$ does not depend on $\wm \in [-1,1]$ or on the characteristic under consideration. We follow the strategy of~\cite{Barzegar2020IIV} in three steps. First, we linearize the system at $\GC(\wm(t))$ (\Cref{Sec: linearization}, \Cref{lem: wminus,lem: spectrum}). Second, we show that the matter variable $\Psi$ decays faster than the geometric variables (\Cref{Sec: psi}, \Cref{prop_decay} and \Cref{cor_Psi}). Third, we close a bootstrap argument (\Cref{Sec: bootstrap}, \Cref{lem: Hubble,lem: metric}) with an energy method (\Cref{Sec: energy}).

\subsubsection{Linearization}\label{Sec: linearization}

We shift the fixed point \eqref{eq_fixed_point_GC} of \eqref{eq_system_VI0} to the origin using the variables (cf.~\cite{Barzegar2020IIV})
\begin{equation}\label{eq: shifted VI0}
    \tsigp
    \coloneqq
    \Sigma_+
    +
    \frac{2}{5}
    \,, \qquad
    \tsign
    \coloneqq
    \Sigma_-
    \,, \qquad
    \ntp
    \coloneqq
    N_+
    -
    \frac{\sqrt{3}}{5}\wm
    \,, \qquad
    \nhat_-
    \coloneqq
    N_-
    -
    \frac{3}{5}
    \,.
\end{equation}
Note that $N_+$ is measured from the member of the $\GC$ family selected by the current value of $\wm$. We set $\widehat{\bm X} \coloneqq (\tsigp, \tsign, \ntp, \nhat_-)$ and $X \coloneqq |\widehat{\bm X}|$. From \eqref{eq_Omega_q_VI0}, we get
\begin{equation*}
    \Omega 
    =
    \frac{12}{25}
    +
    \frac{4}{5}\tsigp
    -
    \frac{6}{5}\nhat_-
    -
    \tsigp^2
    -
    \tsign^2
    -
    \nhat_-^2
    \,, \qquad
    q 
    =
    \frac{4}{5}
    -
    \frac{4}{5}\tsigp
    -
    \frac{6}{5}\nhat_-
    +
    \tsigp^2
    +
    \tsign^2
    -
    \nhat_-^2
    \,.
\end{equation*}

The parameter $\wm$ of the $\GC$ family is not fixed by the dynamics. The following lemma shows that it changes only through $\Sigma_-$ and the matter.

\begin{lemma}\label[lemma]{lem: wminus}
For reflection-symmetric solutions, we have
\begin{equation*}
    \dprime{w}_-
    =
    -\sqrt{3}\,(1 - \wm^2)\, \Sigma_-
    +
    Q_{\wm}
\,; \qquad
    \absol{Q_{\wm}}
    \leq 
    C \left( w_1 + |I_3| \right)
    +
    C X I_4
    \leq
    C \Psi
    \,.
\end{equation*}
\end{lemma}
\begin{proof}
In $\dprime{w}_- = \dprime{w}_2 - \dprime{w}_3$, the term $2\CN_i I_3$ of~\eqref{eq_dt_w_i} gives $2(\CN_2 - \CN_3) I_3 = 4 N_+ I_3$. Moreover, $\nu_2^2 \bar\Sigma = \tensor{\Sigma}{^2_2} \nu_2^2 + (\tensor{\Sigma}{^1_1} - \tensor{\Sigma}{^2_2})\, \nu_1^2 \nu_2^2 + (\tensor{\Sigma}{^3_3} - \tensor{\Sigma}{^2_2})\, \nu_2^2 \nu_3^2$, similarly for $\nu_3^2 \bar\Sigma$, and $\langle \bar\Sigma \rangle = \tensor{\Sigma}{^1_1} w_1 + \tensor{\Sigma}{^2_2} w_2 + \tensor{\Sigma}{^3_3} w_3$. The terms with $\nu_2^2 \nu_3^2$ add up to $2(\tensor{\Sigma}{^2_2} - \tensor{\Sigma}{^3_3}) I_4 = -4\sqrt{3}\, \Sigma_- I_4$, and the terms with $\nu_1^2$ or $w_1$ are $\mathcal{O}(w_1)$, because $\tensor{\Sigma}{^i_i}$ and $N_i$ are bounded (see~\Cref{sec_system_VI0}). Hence, \eqref{eq_dt_w_i} gives
\begin{align*}
    \dprime{w}_-
    &=
    \tensor{\Sigma}{^2_2} w_2
    -
    \tensor{\Sigma}{^3_3} w_3
    -
    \wm \left( \tensor{\Sigma}{^2_2} w_2 + \tensor{\Sigma}{^3_3} w_3 \right)
    +
    4 N_+ I_3 - 4\sqrt{3}\, \Sigma_- I_4 + \mathcal{O}(w_1) \\
    &=
    2 w_2 w_3 \left( \tensor{\Sigma}{^2_2} - \tensor{\Sigma}{^3_3} \right)
    +
    4 N_+ I_3 - 4\sqrt{3}\, \Sigma_- I_4 + \mathcal{O}(w_1)
    \,,
\end{align*}
where we used $w_2 + w_3 = 1 - w_1$. Finally, $2 w_2 w_3 = [(w_2 + w_3)^2 - \wm^2]/2 = (1 - \wm^2)/2 + \mathcal{O}(w_1)$ and $\tensor{\Sigma}{^2_2} - \tensor{\Sigma}{^3_3} = -2\sqrt{3}\,\Sigma_-$ give the claim. The last bound follows from \Cref{def_psi}.
\end{proof}

With Lemma~\ref{lem: wminus}, the system \eqref{eq_system_VI0} becomes
\begin{equation}\label{eq: linearized VI0}
    \dprime{\widehat{\bm X}}
    =
    J_{\wm}\, \widehat{\bm X}
    +
    \bm b
    +
    \mathcal{O}(X^2)
    \,,
\end{equation}
with $\bm b = \left(-3\Omega w_1/2,\, 0,\, - \sqrt3 Q_{\wm}/5,\, 0\right)$, and
\begin{equation*}
    J_{\wm}
        = \begin{pmatrix}
            -\frac{12}{25}  &   0   &   0   &   -\frac{63}{25} \\[3pt]
            \frac{2\sqrt3}{5}\wm    &   -\frac{6}{5}    &   -\frac{6}{5}    &   -\sqrt3\,\wm \\[3pt]
            \frac{6\sqrt3}{25}\wm   &   \frac{21-3\wm^2}{5} &   0   &   -\frac{6\sqrt3}{25}\wm \\[3pt]
            \frac{18}{25}   &   \frac{2\sqrt3}{5}\wm    &   0   &   -\frac{18}{25}
        \end{pmatrix}
    \,,
\end{equation*}
for which a straightforward computation leads to the following lemma, which gives the decay rate $3/5$ of the geometric variables at the linear level.

\begin{lemma}\label[lemma]{lem: spectrum}
For every $\wm \in [-1,1]$, the eigenvalues of $J_{\wm}$ are $-3/5 \pm \mathrm{i}\lambda_{1,2}$, where
\begin{equation*}
    \lambda_{1,2}^2 
    =
    \frac{3}{25}\left(27 + 2\wm^2 \mp 2\sqrt{\wm^4 + 75\wm^2 + 36}\right)
    \,.
\end{equation*}
\end{lemma}
By Lemma~\ref{lem: spectrum}, where $0 < \lambda_1 < \lambda_2$, Lemma~\ref{lem: Lyapunov} in Appendix~\ref{App: linear algebra} applies to $A_{\wm} = J_{\wm}$ with $\alpha = 3/5$. Hence, there is a symmetric matrix $\mathcal{K}_{\wm}$, smooth in $\wm$ and positive definite uniformly in $\wm \in [-1,1]$, such that
\begin{equation}\label{eq: Lyapunov J}
    J_{\wm}^T \mathcal{K}_{\wm}
    +
    \mathcal{K}_{\wm} J_{\wm}
    =
    -\frac{6}{5}\, \mathcal{K}_{\wm}
    \,.
\end{equation}

\para{Linearization of the matter} As in~\cite{Barzegar2020IIV}, the matter enters~\eqref{eq: linearized VI0} only through the source $\bm b$. By \Cref{lem: wminus}, $\bm b$ depends, to linear order, only on $w_1$ and $I_3$, because $I_4$ enters $Q_{\wm}$ only through $X I_4$, which is quadratic in the perturbation $(X, \Psi)$, as $I_4 \leq \Psi$. To linearize the evolution of the matter, we compare the coefficients of~\eqref{eq_system_characteristic} with their values at $\GC(\wm)$. By~\eqref{eq_fixed_point_GC}, \eqref{eq_def_N_pm} and the definition of $\Sigma_\pm$, the full variables satisfy, up to errors $\mathcal{O}(X)$,
\begin{align}\label{eq_GC_values}
\begin{aligned}
    \tensor{\Sigma}{^1_1}
    &=
    -\frac45
\,, \qquad
    &   \tensor{\Sigma}{^2_2}
    &=
    \frac25
\,, \qquad
    &   \tensor{\Sigma}{^3_3}
    &=
    \frac25
\,, \qquad
    &   q
    &=
    \frac45
\,, \\
    N_2
    &=
    \frac{\sqrt{3}}{5} \left( 3 + \wm \right)
\,, \qquad
    &   N_3
    &=
    -\frac{\sqrt{3}}{5} \left( 3 - \wm \right)
\,.
\end{aligned}
\end{align}
Hence, if $X$ is small, we have, for every $\bm p$,
\begin{equation}\label{eq_bounds}
\begin{aligned}
    \frac{q}{2} - \bar\Sigma
        &= \frac{6}{5}\, \nu_1^2
            + \mathcal{O}(X)
    \,, &\qquad
    |\bar\Sigma|
        &\leq \frac{4}{5}
            + CX
    \,, \\
    \frac{2\sqrt{3}}{5} - CX
        &\leq N_2, |N_3|
        \leq \frac{4\sqrt{3}}{5}
            + CX
    \,, &\qquad
    N_2 - N_3
        &= \frac{6\sqrt{3}}{5}
            + \mathcal{O}(X)
    \,, \\
    \big| N_3\nu_3^2 - N_2\nu_2^2 \big|
        &\leq \frac{4\sqrt{3}}{5}
            + CX
    \,, &\qquad
    \frac{|N_3|}{N_2}
        &\in [1/3, 3]
    \,.
\end{aligned}
\end{equation}
Moreover, \eqref{eq_system_characteristic} gives, along every characteristic,
\begin{equation}\label{eq_dt_triple}
    \dprime{(\nu_1\nu_2\nu_3)}
    =
    (N_2 - N_3)\, \nu_2^2\nu_3^2
    +
    \nu_1^2 \big( N_3 \nu_3^2 - N_2 \nu_2^2 \big)
    -
    3\bar\Sigma\, \nu_1\nu_2\nu_3
    \,.
\end{equation}

\para{The index pair $(i, j)$} For $\bm p \in \R^3 \setminus \{0\}$, let
\begin{equation}\label{eq_def_ij}
    (i, j)
    \coloneqq
    \begin{cases}
        (2, 3)  &   \text{if } \cas(\bm p) \geq 0 \,, \\
        (3, 2)  &   \text{if } \cas(\bm p) < 0 \,.
    \end{cases}
\end{equation}
From now on, unless stated otherwise, the indices $i$ and $j$ always denote the pair~\eqref{eq_def_ij} of the momentum under consideration, and so do the indices of the quantities depending on it, e.g., $N_i$, $\nu_j$, $\tensor{\Sigma}{^i_i}$, and $d$ in~\eqref{eq_def_d}. Since $\cas = p_2^2 - p_3^2$, the momentum $\bm p$ lies in one of the two regions of \Cref{fig_sphere} that contain the axes $\pm\e_i$. If $X$ is small, then $N_2 > 0 > N_3$, and~\eqref{eq_xi_N} gives
\begin{equation}\label{eq_xi_ij}
    \xi^2
    =
    |N_i|\, \nu_i^2
    -
    |N_j|\, \nu_j^2
    \,.
\end{equation}
Hence, $\xi^2 \geq 0$ and~\eqref{eq_bounds} give $\nu_j^2 \leq |N_i|\, \nu_i^2/|N_j| \leq 3\nu_i^2$, so that
\begin{equation}\label{eq_nuj}
    \nu_j^2
    =
    \nu_j^2 \left( \nu_1^2 + \nu_i^2 + \nu_j^2 \right)
    \leq
    \nu_1^2
    +
    4 \nu_i^2 \nu_j^2
    \leq
    4\psi
    \,.
\end{equation}
This bound relies on the choice~\eqref{eq_def_ij} of $(i, j)$: $\psi$ also vanishes on the axes $\pm\e_j$, where $\nu_j^2 = 1$. By \Cref{lem_casimir}, the sign of $\cas$, and hence $(i, j)$, is constant along the characteristics. For the moments, we consider separately the momenta with $\cas \geq 0$ and with $\cas < 0$, i.e., assume that $(i, j)$ is the same for all momenta in $\supp f$. If these momenta are close to the axes $\pm\e_i$, then~\eqref{eq_dt_w_i} for $w_1$ and the commutation rule~\eqref{eq_commut_rule}, applied to $\nu_1\nu_2\nu_3$ and $\nu_2^2\nu_3^2$, give, to leading order,
\begin{equation}\label{eq_moments}
    \dprime{\begin{pmatrix} w_1 \\ I_3 \\ I_4 \end{pmatrix}}
        = \begin{pmatrix}
            -\frac{12}{5}   &   2(N_2 - N_3)    &   0 \\[3pt]
            -|N_i|          &   -\frac{6}{5}    &   N_2 - N_3 \\[3pt]
            0               &   -2|N_i|         &   0
        \end{pmatrix}
        \begin{pmatrix} w_1 \\ I_3 \\ I_4 \end{pmatrix}
    \,.
\end{equation}
Hence, to leading order and with all momenta at $\pm\e_i$, the moments evolve independently of $\widehat{\bm X}$, which they source through $\bm b$. The eigenvalues of $J_{\wm}$ have real part $-3/5$ (\Cref{lem: spectrum}), whereas the matrix in~\eqref{eq_moments} has the eigenvalues $-6/5$ and $-6/5 \pm 2\mathrm{i}\, \big[ |N_i|(N_2 - N_3) - 9/25 \big]^{1/2}$, where $|N_i|(N_2 - N_3) \geq 36/25$. Hence, we expect $X = \mathcal{O}(\exp(-3\tau/5)) = \mathcal{O}(t^{-1/3})$ and $w_1, |I_3|, I_4 = \mathcal{O}(\exp(-6\tau/5)) = \mathcal{O}(t^{-2/3})$, i.e., the matter decays faster than the geometric variables and does not affect their rate.

\subsubsection{Estimates along the characteristics}\label{Sec: psi}

As~\eqref{eq_moments} holds only if all momenta are close to the axes, we estimate $\psi$ along the characteristics. At $\GC(\wm)$, the normalized momenta move on the unit sphere as follows (cf.~\Cref{fig_sphere}). The axes $\pm\e_2$, $\pm\e_3$ attract all momenta with $\cas \neq 0$, and, close to them, $\psi$ decays at the rate $6/5$. On $\{\cas = 0\}$, the momenta move away from the axes $\pm\e_1$ to four saddle points with $\nu_1^2 = (9 - \wm^2)/12$. A momentum close to $\{\cas = 0\}$ stays close to these saddles for a long time before it moves to one of the axes $\pm\e_2$, $\pm\e_3$. During this time, $\psi$ does not decay, but the particle loses energy relative to the other particles, since $\xi$ grows at the rate $6\nu_1^2/5 \geq 4/5$ there (see~\eqref{eq_def_chi} below), which is faster than the rate $3/5$ of the geometric variables.

We make this precise in three steps: close to the axes $\pm\e_2$, $\pm\e_3$ (\Cref{lem_d}), away from them (\Cref{lem_G}), and close to $\{\cas = 0\}$ (\Cref{lem_cone}). \Cref{prop_decay} combines these steps for a single particle, and \Cref{cor_Psi} averages over the particles.

\para{Assumptions and basic facts} Throughout this section, we assume that $X \leq c$ on an interval $[\tau_0, \tau_1]$ and $\int_{\tau_0}^{\tau_1} X \,\diff\tau \leq 1$, where $c > 0$ is a small constant, and we consider a characteristic with $\cas \neq 0$. By~\eqref{eq_dt_xi_char} and~\eqref{eq_bounds}, we have
\begin{equation}\label{eq_dt_ln_xi}
    \dprime{(\ln\xi)}
    =
    \frac{6}{5}\, \nu_1^2
    +
    \mathcal{O}(X)
    \,.
\end{equation}
Hence, $\xi$ grows where $\nu_1 \neq 0$, and $\xi(\tau_b) \geq \xi(\tau_a)/C$ for $\tau_a \leq \tau_b$. Moreover, $\xi \leq 12^{1/4}$ by \Cref{lem_xi}, and, by~\eqref{eq_xi_ij} and~\eqref{eq_nuj}, there is a constant $C_0$ such that $\xi \geq 1/C_0$ where $\psi \leq 1/C_0$. In words, $\xi$ is bounded away from zero close to the axes $\pm\e_i$, and $\psi$ is bounded away from zero close to $\{\cas = 0\}$, namely where $\xi < 1/C_0$.

\para{Close to the axes} Close to the axes $\pm\e_i$, i.e., where $\nu_1$ and $\nu_2\nu_3$ are small, \eqref{eq_system_characteristic} and~\eqref{eq_GC_values} give, to leading order,
\begin{equation}\label{eq_lin_char}
\begin{aligned}
    \dprime{\nu}_1
    &=
    -\frac{6}{5}\, \nu_1
    +
    (N_2 - N_3)\, \nu_2\nu_3
    \,, \\
    \dprime{(\nu_2\nu_3)}
    &=
    -|N_i|\, \nu_1
    \,.
\end{aligned}
\end{equation}
That is, $\nu_2\nu_3$ is a damped oscillator, ${(\nu_2\nu_3)}'' + 6\dprime{(\nu_2\nu_3)}/5 + |N_i|(N_2 - N_3)\, \nu_2\nu_3 = 0$, with damping rate $3/5$ and frequency $\omega$, where $\omega^2 \coloneqq |N_i|(N_2 - N_3) - 9/25 \geq 1$ by~\eqref{eq_bounds}. As one checks directly, the quadratic form $[\dprime{(\nu_2\nu_3)} + 3\nu_2\nu_3/5]^2 + \omega^2 \nu_2^2\nu_3^2$ decays exactly at the rate $6/5$. Replacing $\dprime{(\nu_2\nu_3)}$ by $-|N_i|\, \nu_1$ and dividing by $|N_i|$, we obtain
\begin{equation}\label{eq_def_d}
    d
    \coloneqq
    |N_i| \Big( \nu_1 - \frac{3\nu_2\nu_3}{5|N_i|} \Big)^2
    +
    \frac{\omega^2}{|N_i|}\, \nu_2^2\nu_3^2
    =
    |N_i|\, \nu_1^2
    -
    \frac{6}{5}\, \nu_1\nu_2\nu_3
    +
    (N_2 - N_3)\, \nu_2^2\nu_3^2
    \,.
\end{equation}
\begin{lemma}\label[lemma]{lem_d}
We have $C^{-1}\psi \leq d \leq C\psi$ and
\begin{equation}\label{eq_dt_d}
    \dprime d
    \leq
    - \Big[ \frac{6}{5} - C (\psi + X) \Big]\, d
    \,.
\end{equation}
\end{lemma}
\begin{proof}
By~\eqref{eq_bounds}, the coefficients $|N_i|$, $N_2 - N_3$ and $\omega^2$ lie in $[1/C, C]$. Hence, the second expression in~\eqref{eq_def_d} gives $d \leq C\psi$, and the first one gives $\nu_2^2\nu_3^2 \leq Cd$ and then $\nu_1^2 \leq Cd$, i.e., $\psi \leq Cd$. For~\eqref{eq_dt_d}, we compare~\eqref{eq_lin_char} with the exact equations
\begin{equation*}
\begin{aligned}
    \dprime{\nu}_1
    &=
    \big( \tensor{\Sigma}{^1_1} - \bar\Sigma \big)\, \nu_1
    +
    (N_2 - N_3)\, \nu_2\nu_3
    \,, \\
    \dprime{(\nu_2\nu_3)}
    &=
    \big( N_3\nu_3^2 - N_2\nu_2^2 \big)\, \nu_1
    -
    \big( \tensor{\Sigma}{^1_1} + 2\bar\Sigma \big)\, \nu_2\nu_3
    \,,
\end{aligned}
\end{equation*}
which follow from~\eqref{eq_system_characteristic} and $\sum_k \tensor{\Sigma}{^k_k} = 0$. By~\eqref{eq_GC_values} and~\eqref{eq_nuj}, their coefficients differ from those of~\eqref{eq_lin_char} by $\mathcal{O}(\psi + X)$, and $\dprime{N}_i = (q - 2\tensor{\Sigma}{^i_i})\, N_i = \mathcal{O}(X)$. As $\dprime d = -6d/5$ for~\eqref{eq_lin_char}, we get $\dprime d = -6d/5 + \mathcal{O}\big( (\psi + X)\, \psi \big)$, and $\psi \leq Cd$ gives~\eqref{eq_dt_d}.
\end{proof}

\para{Away from the axes} Away from the axes, $\psi$ need not decay. However, $\xi$ grows where $\nu_1 \neq 0$, and $\nu_1$ cannot stay small where $\nu_2\nu_3 \neq 0$, as $\dprime{\nu}_1$ contains $(N_2 - N_3)\, \nu_2\nu_3$. Hence, a particle stays away from the axes only for a time that is controlled by the growth of $\xi$.
\begin{lemma}\label[lemma]{lem_G}
For $\tau_0 \leq \tau_a \leq \tau_b \leq \tau_1$, we have
\begin{equation}\label{eq_int_psi}
    \int_{\tau_a}^{\tau_b} \psi \,\diff\tau
    \leq
    C \left[ 
        1 + \ln\frac{\xi(\tau_b)}{\xi(\tau_a)}
    \right]
    \,.
\end{equation}
\end{lemma}
\begin{proof}
Integrating~\eqref{eq_dt_ln_xi} gives $\int_{\tau_a}^{\tau_b} \nu_1^2 \,\diff\tau \leq C[1 + \ln(\xi(\tau_b)/\xi(\tau_a))]$. Moreover, by~\eqref{eq_dt_triple} and~\eqref{eq_bounds}, and by Young's inequality for the term with $\bar\Sigma$, we have $\dprime{(\nu_1\nu_2\nu_3)} \geq \nu_2^2\nu_3^2/2 - C\nu_1^2$. Integrating, and using $|\nu_1\nu_2\nu_3| \leq 1/2$, we get $\int_{\tau_a}^{\tau_b} \nu_2^2\nu_3^2 \,\diff\tau \leq 2 + C \int_{\tau_a}^{\tau_b} \nu_1^2 \,\diff\tau$.
\end{proof}

\para{Close to $\{\cas = 0\}$} Let $\tilde\nu_1$ and $\tilde\nu_*$ be as in the proof of \Cref{prop: GC}. On $\{\cas = 0\}$, $\tilde\nu_1$ is a coordinate on each of the four arcs between $\pm\e_1$, and it moves to the value $\tilde\nu_*$ of the saddles. Close to $\{\cas = 0\}$, the same holds up to small errors:
\begin{equation}\label{eq_dt_nu_tilde}
    \dprime{\tilde\nu}_1
    =
    \frac{6}{5}\, \big( 1 - \tilde\nu_1^2 \big) \big( \tilde\nu_* - \tilde\nu_1 \big)
    +
    \mathcal{O}(\xi^2 + X)
    \,,
\end{equation}
where $\tilde\nu_* = 5\sqrt{N_2|N_3|}/6 + \mathcal{O}(X)$ and $\tilde\nu_*^2 = (9 - \wm^2)/12 + \mathcal{O}(X)$ by~\eqref{eq_GC_values}, with $(9 - \wm^2)/12 \in [2/3, 3/4]$.
Indeed, \eqref{eq_dt_V1} gives $\dprime{\tilde\nu}_1 = (N_2 - N_3)\, |\nu_2\nu_3| + (\tensor{\Sigma}{^1_1} - \bar\Sigma)\, \tilde\nu_1$, where $\tensor{\Sigma}{^1_1} - \bar\Sigma = -6(1 - \tilde\nu_1^2)/5 + \mathcal{O}(X)$ by~\eqref{eq_GC_values}. By~\eqref{eq_xi_ij} and $\nu_i^2 + \nu_j^2 = 1 - \nu_1^2$, we have $(N_2 - N_3)\, \nu_i^2 = |N_j|(1 - \nu_1^2) + \xi^2$ and $(N_2 - N_3)\, \nu_j^2 = |N_i|(1 - \nu_1^2) - \xi^2$. Multiplying these, taking the square root, and using $N_2|N_3| \geq 1/C$ and $\xi^2 \leq C(1 - \nu_1^2)$, we get $(N_2 - N_3)\, |\nu_2\nu_3| = \sqrt{N_2|N_3|}\, (1 - \nu_1^2) + \mathcal{O}(\xi^2) = 6\tilde\nu_* (1 - \nu_1^2)/5 + \mathcal{O}(\xi^2 + X)$.
\begin{lemma}\label[lemma]{lem_cone}
There is a constant $r > 0$ such that, if $\xi^2 < r$ on an interval $[\tau_a, \tau_b) \subset [\tau_0, \tau_1]$, then
\begin{equation}\label{eq_xi_growth}
    \xi(\tau_b)
    \geq
    C^{-1}\, \xi(\tau_a)\, e^{18(\tau_b - \tau_a)/25}
    \,.
\end{equation}
\end{lemma}
\begin{proof}
By~\eqref{eq_dt_ln_xi}, $\dprime{(\ln\xi)} \geq 18/25$ where $\nu_1^2 \geq 5/8$, as $6/5 \cdot 5/8 = 3/4 > 18/25$. Hence, it suffices to show that the particle spends only a bounded time in the \emph{band} $\{\nu_1^2 < 5/8\}$, where $\nu_1$ is small. We note the following, for $r$ and $c$ small.
\begin{enumerate}[label=(\textit{\roman*})]
    \item The sign of $\nu_2\nu_3$ changes only close to $\pm\e_1$. Indeed, $\nu_i \neq 0$ by~\eqref{eq_xi_ij}, as $\xi > 0$. Hence, the sign changes only where $\nu_j = 0$, and there $\xi^2 = |N_i|\, \nu_i^2 < r$, so that $|\nu_1| > 9/10$.
    \item Once the particle is in the region $\{|\nu_1| \leq 9/10\}$, it stays there. Indeed, as $\tilde\nu_*$ lies between $4/5$ and $9/10$, \eqref{eq_dt_nu_tilde} shows that $\tilde\nu_1$ decreases where $\tilde\nu_1 = 9/10$ and increases where $\tilde\nu_1 = -9/10$.
    \item In the band, $\tilde\nu_1$ increases at a rate bounded from below by a positive constant, by~\eqref{eq_dt_nu_tilde}, as $\tilde\nu_* > \sqrt{5/8}$.
\end{enumerate}
By (\textit{i}) and (\textit{ii}), $\tilde\nu_1$ is continuous once the particle has entered $\{|\nu_1| \leq 9/10\}$, which contains the band. Hence, by (\textit{iii}), the particle crosses the band at most once, within a bounded time $T$. Thus, $\dprime{(\ln\xi)} \geq 18/25$ on $[\tau_a, \tau_b]$, except on an interval of length at most $T$, on which $\dprime{(\ln\xi)} \geq -CX$. This gives~\eqref{eq_xi_growth}.
\end{proof}

\para{Decay along a characteristic} It follows from~\eqref{eq_def_xi} that the energy of the particle is $\absolg{\bm p} = |\cas|^{1/2} (H\sqrt{\det g})^{-1/2} \xi^{-1}$, where $\cas$ is constant along the characteristic and the factor $(H\sqrt{\det g})^{-1/2}$ is the same for all particles. Hence, up to these factors, the contribution $\absolg{\bm p}\, \psi$ of the particle to $\Psi$ is
\begin{equation}\label{eq_def_chi}
    \chi
    \coloneqq
    \frac{\psi}{\xi}
    \,.
\end{equation}
\begin{proposition}\label[proposition]{prop_decay}
For $\tau \in [\tau_0, \tau_1]$, we have
\begin{equation}\label{eq_decay}
    \chi(\tau)
    \leq
    C\, \chi(\tau_0) \min\Big\{ e^{-18(\tau - \tau_0)/25} ,\; \xi(\tau_0)^{-2/3}\, e^{-6(\tau - \tau_0)/5} \Big\}
    \,.
\end{equation}
\end{proposition}
That is, a particle close to $\{\cas = 0\}$ is delayed: as long as it stays close to $\{\cas = 0\}$, i.e., for a time of order $|\ln\xi(\tau_0)|$, its contribution $\chi$ to $\Psi$ decays only at the rate $18/25$, and afterwards at the rate $6/5$. After averaging, the first bound in~\eqref{eq_decay}, with the slower rate but a constant that is the same for all particles, closes the bootstrap argument. The second one, with the optimal rate but a constant that accounts for the delay, gives the sharp rate of $\Psi$.
\begin{proof}
Let $r$ be as in \Cref{lem_cone}, with $r \leq 1/C_0^2$, and let $\tau_c$ be the time at which the particle leaves the region $\{\xi^2 < r\}$ close to $\{\cas = 0\}$, i.e., the first time in $[\tau_0, \tau_1]$ with $\xi^2 \geq r$, and $\tau_c \coloneqq \tau_1$ if there is none.

\textit{Before $\tau_c$.} If $\tau_c > \tau_0$, then $\psi(\tau_0) \geq 1/C_0$, as $\psi$ is bounded away from zero close to $\{\cas = 0\}$. Hence, by $\psi \leq 1$ and \Cref{lem_cone}, we have $\chi(\tau) \leq 1/\xi(\tau) \leq C\, \xi(\tau_0)^{-1} \exp(-18(\tau - \tau_0)/25) \leq C\, \chi(\tau_0)\, \exp(-18(\tau - \tau_0)/25)$. Moreover, as $\xi(\tau_c)^2 \leq r$, \Cref{lem_cone} bounds the delay: $\exp(18(\tau_c - \tau_0)/25) \leq C\, \xi(\tau_0)^{-1}$. This also holds if $\tau_c = \tau_0$, as $\xi \leq 12^{1/4}$.

\textit{After $\tau_c$.} If $\tau_c < \tau_1$, then $\xi(\tau_c)^2 \geq r$, so that $\sqrt{r}/C \leq \xi \leq 12^{1/4}$ on $[\tau_c, \tau_1]$. Hence, $\chi$, $\psi$ and $d$ are comparable, and \Cref{lem_G} gives $\int_{\tau_c}^{\tau_1} \psi \,\diff\tau \leq C$. Integrating~\eqref{eq_dt_d}, we see that $d$, and hence $\chi$, decays at the rate $6/5$: $\chi(\tau) \leq C\, \chi(\tau_c)\, \exp(-6(\tau - \tau_c)/5)$.

\textit{Conclusion.} With $\tau_m \coloneqq \min\{\tau, \tau_c\}$, both steps give $\chi(\tau) \leq C\, \chi(\tau_0) \exp(-18(\tau_m - \tau_0)/25 - 6(\tau - \tau_m)/5)$. As $18/25 < 6/5$, this gives the first bound in~\eqref{eq_decay}. As $\exp(12(\tau_m - \tau_0)/25) \leq \exp(12(\tau_c - \tau_0)/25) \leq C\, \xi(\tau_0)^{-2/3}$, it also gives the second one.
\end{proof}

\para{Averaging} Where $\cas \neq 0$, we have $\psi = \xi\chi$. Hence, if $\{\cas = 0\}$ carries no energy, then
\begin{equation}\label{eq_Psi_Xi}
    \frac{\Psi}{\Xi}
    =
    \frac{\langle \xi\chi \rangle}{\langle \xi \rangle}
    \,,
\end{equation}
i.e., $\Psi/\Xi$ is the average of $\chi$ with respect to the weight $\xi f \absolg{\bm p}\, \pmeasure$. By \Cref{def_average}, this weight is, up to a factor depending only on time, $f\, |\cas|^{1/2}\, \bdiff p_1 \wedge \bdiff p_2 \wedge \bdiff p_3$, which is transported by the characteristic flow. Hence, the weights do not depend on time. As noted after \Cref{prop: Collins}, $\{\cas = 0\}$ carries no energy if $f_0$ is a function.
\begin{corollary}\label[corollary]{cor_Psi}
Assume, in addition, that $\{\cas = 0\}$ carries no energy and that $\Psi(\tau_0) \leq c$. Then, for $\tau \in [\tau_0, \tau_1]$,
\begin{align}
    \Psi(\tau)
    &\leq
    C\, \Psi(\tau_0)\, e^{-18(\tau - \tau_0)/25}
    \,, \label{eq_Psi_a} \\
    \Psi(\tau)
    &\leq
    C\, \big\langle \xi^{-2/3} \psi \big\rangle(\tau_0)\, e^{-6(\tau - \tau_0)/5}
    \,. \label{eq_Psi_b}
\end{align}
\end{corollary}
\begin{proof}
By \Cref{lem_xi}, $\Xi \leq 12^{1/4}$. As $\xi \geq 1/C_0$ where $\psi \leq 1/C_0$, and the energy fraction where $\psi > 1/C_0$ is at most $C_0 \Psi$, we have $\Xi(\tau_0) \geq [1 - C_0 \Psi(\tau_0)]/C_0 \geq 1/(2C_0)$ if $c \leq 1/(2C_0)$. Averaging the first bound in~\eqref{eq_decay} over all characteristics with the time-independent weights of~\eqref{eq_Psi_Xi} gives $\Psi(\tau)/\Xi(\tau) \leq C\, \exp(-18(\tau - \tau_0)/25)\, \Psi(\tau_0)/\Xi(\tau_0)$, hence~\eqref{eq_Psi_a}. Similarly, the second bound and $\xi^{1/3}\chi = \xi^{-2/3}\psi$ give~\eqref{eq_Psi_b}.
\end{proof}

\subsubsection{Bootstrap argument}\label{Sec: bootstrap}

We use a bootstrap argument as in \cite{Barzegar2020IIV, BarzegarFajmanHeissel2020} (see, e.g., \cite{RendallBook} for a discussion, and \cite{TaoBook} for a rigorous proof of the bootstrap principle).

Let $\varepsilon$ be as in \Cref{thm_A}, so that $X(t_0) + \Psi(t_0) \leq \varepsilon$. Let $K \geq 2$ be a constant to be fixed below. We say that the bootstrap assumptions hold on $[t_0, \mathcal{T})$ if, for $t \in [t_0, \mathcal{T})$,
\begin{equation}\label{eq: bootstrap VI0}
\begin{aligned}
    X(t)
    &\leq
    K \varepsilon \left(\frac{t}{t_0}\right)^{-1/3}
    \,, \\
    \Psi(t)
    &\leq
    K \varepsilon \left(\frac{t}{t_0}\right)^{-2/5}
    \,.
\end{aligned}
\end{equation}
We show that \eqref{eq: bootstrap VI0} then holds with $K$ replaced by $K/2$, provided $\varepsilon$ is small enough. As long as the bootstrap assumptions hold, $H$ is positive and bounded (Lemma~\ref{lem: Hubble}), so the mean curvature $k = -3H$ is bounded and the solution can be continued. A continuity argument then gives $\mathcal{T} = \infty$ (cf.~\cite{Rendall93Cencorship, RendallBook, Barzegar2020IIV}). As $f_0$ is smooth, the set $\{\cas = 0\}$ carries no energy. By~\eqref{eq: bootstrap VI0}, \eqref{eq: integrated bootstrap} below and $\Psi(t_0) \leq \varepsilon$, we can take $K\varepsilon$ so small that \Cref{prop_decay} and \Cref{cor_Psi} apply on $[\tau_0, \tau(t)]$, with $\tau_0 \coloneqq \tau(t_0)$, for every $t \in [t_0, \mathcal{T})$.

\subsubsection{Estimate of the Hubble parameter}

Under the bootstrap assumptions, $H$ and the metric are close to those of $\GC(\wm)$.

\begin{lemma}\label[lemma]{lem: Hubble}
Assume that the bootstrap assumptions hold. Then,
\begin{equation}\label{eq: H estimate}
    H
        = \frac{5}{9}\, t^{-1} \left[
            1 + \mathcal{O} \big(K\varepsilon\, (t/t_0)^{-1/3}\big)
        \right]
    \,, \qquad
    \int_{t_0}^t H \,\diff \tilde t
    =
    \frac{5}{9}\ln(t/t_0)
    +
    \mathcal{O}(K\varepsilon)
    \,.
\end{equation}
\end{lemma}

\begin{proof}
By \eqref{eq_dt_H}, $\p_t(H^{-1}) = 1 + q = 9/5 + \mathcal{O}(X)$. Integrating on $[t_0, t)$ and using $H(t_0)^{-1} = 9 t_0/5$ (Remark~\ref{rem: time origin}) finishes the proof.
\end{proof}
Lemma~\ref{lem: Hubble} and \eqref{eq: bootstrap VI0} imply
\begin{equation}\label{eq: integrated bootstrap}
    \int_{t_0}^\infty H\,(X + \Psi)\,\diff t
    \leq
    CK\varepsilon
    \,.
\end{equation}

\subsubsection{Estimate of the metric components}

\begin{lemma}\label[lemma]{lem: metric}
Assume that the bootstrap assumptions hold. Then,
\begin{equation*}
    g_{11}
    =
    t^{2}\left[ \mathcal{G}_{11} + \mathcal{O}(K\varepsilon\, (t/t_0)^{-1/3}) \right]
    \,, \qquad
    g_{ii}
    =
    t^{2/3}\left[ \mathcal{G}_{ii} + \mathcal{O}(K\varepsilon\, (t/t_0)^{-1/3}) \right]
    \,, \quad
    i
    =
    2,3
    \,,
\end{equation*}
where $\mathcal{G}_{kk}$ are positive constants.
\end{lemma}
\begin{proof}
From \eqref{eq: dt ln gii}, we have $\p_t\ln g_{kk} = 2H(1 - \tensor{\Sigma}{^k_k})$. Using $1 - \tensor{\Sigma}{^1_1} = 9/5 + \mathcal{O}(X)$ and $1 - \tensor{\Sigma}{^i_i} = 3/5 + \mathcal{O}(X)$ for $i = 2,3$, Lemma~\ref{lem: Hubble} gives $2H(1-\tensor{\Sigma}{^1_1}) = 2t^{-1} [ 1 + \mathcal{O}(K\varepsilon (t/t_0)^{-1/3})]$ and $2H(1-\tensor{\Sigma}{^i_i}) = 2t^{-1}/3 [1 + \mathcal{O}(K\varepsilon (t/t_0)^{-1/3})]$. Integrating on $[t_0, t)$ yields the claim.
\end{proof}

\subsubsection{Energy method}\label{Sec: energy}

Following the energy method of \cite{BarzegarFajmanHeissel2020}, we define for the system \eqref{eq: linearized VI0} the energy functional
\begin{equation*}
    \En 
    \coloneqq
    \widehat{\bm X}^{\, T} \mathcal{K}_{\wm}\, \widehat{\bm X}
    \,,
\end{equation*}
with $\mathcal{K}_{\wm}$ from \eqref{eq: Lyapunov J}. It is coercive, i.e., $C^{-1}X^2 \leq \En \leq C X^2$ uniformly in $\wm$, and it vanishes exactly when the geometric variables coincide with those of $\GC(\wm)$. For the linear system $\dprime{\widehat{\bm X}} = J_{\wm}\, \widehat{\bm X}$ with fixed $\wm$, \eqref{eq: Lyapunov J} gives
\begin{equation*}
    \dprime{\En} 
    =
    \widehat{\bm X}^{\, T} \left( J_{\wm}^T \mathcal{K}_{\wm} + \mathcal{K}_{\wm} J_{\wm} \right) \widehat{\bm X}
    =
    -\frac{6}{5}\En
    \,,
\end{equation*}
i.e., $\En$ decays at the rate $6/5$ at the linear level, which is the purpose of $\mathcal{K}_{\wm}$.

For the full system \eqref{eq: linearized VI0}, the variation of $\wm$, the matter source and the nonlinear terms contribute in addition. Using Lemma~\ref{lem: wminus} and $|\p_{\wm} \mathcal{K}_{\wm}| \leq C$, which holds as $\mathcal{K}_{\wm}$ is smooth on the compact interval $[-1,1]$, we find
\begin{equation*}
    \dprime{\En}
    =
    -\frac{6}{5}\En
    +
    \widehat{\bm X}^{\, T} \p_{\wm} \mathcal{K}_{\wm}\, \widehat{\bm X}\; \dprime{w}_-
    +
    2\widehat{\bm X}^{\, T} \mathcal{K}_{\wm}\left[ \bm b + \mathcal{O}(X^2) \right]
    \,,
\end{equation*}
hence,
\begin{equation}\label{eq: energy estimate}
    \Big| \dprime{\En} + \tfrac{6}{5}\En \Big|
    \leq
    C(X + {\Psi})\En
    +
    C {\Psi} \En^{1/2}
\,.
\end{equation}
Imposing the bootstrap assumptions, \eqref{eq_Psi_a} and Lemma~\ref{lem: Hubble}, by which $\exp(-18\tau/25) \sim t^{-2/5}$, give, for $K\varepsilon$ small,
\begin{equation}\label{eq_Psi_decay}
    \Psi(t)
    \leq
    C_1 \varepsilon \left(\frac{t}{t_0}\right)^{-2/5}
    \,,
\end{equation}
with $C_1$ independent of $K$. Hence, by~\eqref{eq: energy estimate} and Lemma~\ref{lem: Hubble},
\begin{equation*}
    \p_t \En^{1/2}
    \leq
    -\frac{1}{3}t^{-1}\En^{1/2}
    +
    CK\varepsilon\, t^{-1}\left(\frac{t}{t_0}\right)^{-1/3} \En^{1/2}
    +
    C\varepsilon\, t^{-1}\left(\frac{t}{t_0}\right)^{-2/5}
    \,.
\end{equation*}
Thus, $\widetilde{\En} \coloneqq (t/t_0)^{1/3} \En^{1/2}$ satisfies
\begin{equation*}
    \p_t \widetilde{\En}
    \leq
    CK\varepsilon\, t^{-1}\left(\frac{t}{t_0}\right)^{-1/3} \widetilde{\En}
    +
    C\varepsilon\, t^{-1}\left(\frac{t}{t_0}\right)^{-1/15}
    \,,
\end{equation*}
and Gr\"onwall's inequality gives $\widetilde{\En} \leq \exp(3CK\varepsilon) \big[ \widetilde{\En}(t_0) + 15 C\varepsilon \big] \leq C\varepsilon$ for $CK\varepsilon \leq 1$. Thus,
\begin{equation}\label{eq: X decay}
    X(t)
    \leq
    C_2 \varepsilon \left(\frac{t}{t_0}\right)^{-1/3}
    \,,
\end{equation}
with $C_2$ independent of $K$. Choosing $K = 2\max\{C_1, C_2\}$ and then $\varepsilon$ small enough improves \eqref{eq: bootstrap VI0}. This closes the bootstrap argument.

\subsubsection{Conclusion of the proof}\label{Sec: conclusion}

From \Cref{lem: wminus}, \eqref{eq: X decay} and~\eqref{eq_Psi_decay}, we get
\begin{equation*}
    |\p_t\wm|
    \leq
    C H (X + \Psi)
    \leq
    C\varepsilon\, t^{-1}\left(\frac{t}{t_0}\right)^{-1/3}
    \,.
\end{equation*}
Hence, $\wm^{\infty} \coloneqq \lim_{t\to\infty}\wm(t)$ exists, with $|\wm - \wm^{\infty}| \leq C\varepsilon(t/t_0)^{-1/3}$ and $|\wm^{\infty} - \wm(t_0)| \leq C\varepsilon$. Thus, $N_+ - (\sqrt3/5)\wm^{\infty} = \ntp + (\sqrt3/5)(\wm - \wm^{\infty}) = \mathcal{O}(t^{-1/3})$. The statement on $H$ is Lemma~\ref{lem: Hubble}. Lemma~\ref{lem: metric} implies $g = \diag(t^2, t^{2/3}, t^{2/3})\,[\mathcal{G} + \mathcal{O}(t^{-1/3})]$ with $\mathcal{G} \coloneqq \diag(\mathcal{G}_{11}, \mathcal{G}_{22}, \mathcal{G}_{33})$. Inserting this and Lemma~\ref{lem: Hubble} into the definition of $N_\pm$ gives
\begin{equation*}
    N_+
    =
    \frac{9}{10}\,\frac{\mathcal{G}_{22} - \mathcal{G}_{33}}{\sqrt{\det \mathcal{G}}}
    +
    \mathcal{O}(t^{-1/3})
    \,, \qquad
    N_-
    =
    \frac{9}{10\sqrt3}\,\frac{\mathcal{G}_{22} + \mathcal{G}_{33}}{\sqrt{\det \mathcal{G}}}
    +
    \mathcal{O}(t^{-1/3})
    \,.
\end{equation*}
Comparing with $N_- \to 3/5$ and $N_+ \to (\sqrt3/5)\wm^{\infty}$ yields $\mathcal{G}_{11} = 27/[9 - (\wm^{\infty})^2]$ and $\mathcal{G}_{22}/\mathcal{G}_{33} = (3+\wm^{\infty})/(3-\wm^{\infty})$, i.e., $\mathcal{G} = \diag(\mathfrak{a}_1, \mathfrak{a}_2, \mathfrak{a}_3)$ of $\GC(\wm^{\infty})$.

\para{Decay of the matter} Since $f_0$ is bounded with compact support in $\R^3 \setminus \{0\}$, and $|\cas|^{-1/3}$ is locally integrable on $\R^3$, \eqref{eq_def_xi} gives $\langle \xi^{-2/3} \rangle(t_0) < \infty$. Hence, \eqref{eq_Psi_b} and Lemma~\ref{lem: Hubble} give $\Psi = \mathcal{O}(\exp(-6\tau/5)) = \mathcal{O}(t^{-2/3})$, and $w_1 \leq \Psi$ by \Cref{def_psi}.

\para{Sharpness} The lower bound in~\eqref{eq: energy estimate}, $\dprime{\En} \geq -6\En/5 - C(X + \Psi)\En - C\Psi \En^{1/2}$, and~\eqref{eq_Psi_a} give
\begin{equation*}
    e^{3(\tau - \tau_0)/5}\, \En^{1/2}(\tau)
    \geq
    e^{-CK\varepsilon} \Big[ \En^{1/2}(\tau_0) - C\, \Psi(\tau_0) \Big]
    \,.
\end{equation*}
Since $C^{-1}X^2 \leq \En \leq C X^2$ and $\exp(-3\tau/5) \sim t^{-1/3}$ by Lemma~\ref{lem: Hubble}, there is a constant $C_3$ such that $X(t) \geq C_3^{-1} X(t_0)\, (t/t_0)^{-1/3}$ for all $t \geq t_0$ whenever $\Psi(t_0) \leq X(t_0)/C_3$, which holds for an open set of data. This completes the proof of \Cref{thm_A}.

\subsubsection{Uniform convergence of the momenta}\label{Sec: sharp}

\begin{proof}[Proof of \Cref{thm_B}]
    As shown in the proof of \Cref{thm_A}, \eqref{eq: bootstrap VI0} and~\eqref{eq: integrated bootstrap} hold for all $t \geq t_0$. Since $\supp f_0$ is compact and $\xi(t_0, \cdot)$ is continuous, the assumption $\cas \neq 0$ on $\supp f_0$ gives $\xi \geq \delta$ on $\supp f_0$ for some $\delta > 0$. For a characteristic with $\bm P(t_0) \in \supp f_0$, we have $\chi(\tau_0) \leq 1/\delta$, as $\psi \leq 1$. Hence, the second bound in~\eqref{eq_decay} and $\xi \leq 12^{1/4}$ give $\psi(\tau) \leq C \delta^{-5/3}\, \exp(-6(\tau - \tau_0)/5)$. As $\exp(-6\tau/5) \sim t^{-2/3}$ by Lemma~\ref{lem: Hubble}, $\sup_{\supp f(t, \cdot)} \psi = \mathcal{O}(t^{-2/3})$.
\end{proof}

\begin{proof}[Proof of \Cref{cor: symmetric}]
    The map $\e_1 \mapsto \e_1$, $\e_2 \leftrightarrow \e_3$ preserves \eqref{eq_structure_constants_VI0}. It exchanges $g_{22} \leftrightarrow g_{33}$, $\tensor{\Sigma}{^2_2} \leftrightarrow \tensor{\Sigma}{^3_3}$ and $w_2 \leftrightarrow w_3$, and, since $\hat n = (0, 1, -1)$, it maps $N_2 \mapsto -N_3$. Hence, it acts on the variables as
\begin{equation*}
    (\Sigma_+, \Sigma_-, N_+, N_-, w_1, \wm)
    \mapsto
    (\Sigma_+, -\Sigma_-, -N_+, N_-, w_1, -\wm)
\,,
\end{equation*}
    which leaves \eqref{eq_system_VI0} invariant, and together with $P_2 \leftrightarrow P_3$ it leaves \eqref{eq_characteristics_VI0} invariant. Symmetric data are mapped to themselves, so by uniqueness the solution is symmetric for all times, i.e., $\Sigma_- = N_+ = \wm = 0$. \Cref{thm_A} applies with $\wm(t_0) = \wm^{\infty} = 0$, and the solution converges to $\GC(0)$. Within the symmetric class, the family $\GC(\wm)$ reduces to the single point $\GC(0)$, which is therefore an isolated fixed point.
\end{proof}

\section*{Acknowledgments}

HB was funded by the Austrian Science Fund (FWF) [Grant DOI: 10.55776/J4803]. QV was funded in part by the National Science Center (NCN), Poland under grant number OPUS 2021/41/B/ST9/00757. For the purpose of Open Access, the authors have applied a CC-BY public copyright license to any author-accepted manuscript version arising from this submission.

\subsection*{Declaration of Usage of AI tools}

The authors used Claude Opus 5.5 (Anthropic) to assist with literature search, checking computations, refining parts of the proofs and text, and language editing. All content was verified by the authors, who take full responsibility for it.

\begin{appendices}

\section{Bianchi frames and the Vlasov equation}\label{App: Vlasov}

\para{Local coordinates} The $1$-forms $\w^i$ satisfy the Maurer--Cartan equation $\bdiff \w^i = - \tensor{C}{_{jk}^i}\, \w^j \wedge \w^k/2$, which determines them in local coordinates (cf.~\cite[Table~8.2]{ExactSolutions}). For Bianchi type VI$_0$,
\begin{equation*}
    \w^1
    =
    \bdiff x
    \,, \qquad
    \w^2
    =
    \cosh x \, \bdiff y
    +
    \sinh x \, \bdiff z
    \,, \qquad
    \w^3
    =
    \sinh x \, \bdiff y
    +
    \cosh x \, \bdiff z
    \,.
\end{equation*}

\para{The Vlasov equation in covariant momenta} Since $\bdiff p_1 \wedge \bdiff p_2 \wedge \bdiff p_3 = \det g\, \bdiff p^1 \wedge \bdiff p^2 \wedge \bdiff p^3$ on each fiber, in the covariant variables $\pmeasure = (\det g)^{-1/2}\, \bdiff p_1 \wedge \bdiff p_2 \wedge \bdiff p_3$, with the same orientation. Along a geodesic, $\diff p_i/\diff\lambda = \sfg(\dot{\bm\gamma}, \nabla_{\dot{\bm\gamma}} \e_i)$. Since $\nabla_{\e_0}\e_0 = \bm 0$ and $\nabla_{\e_0}\e_i = \nabla_{\e_i}\e_0 = -\tensor{k}{^j_i}\e_j$, the terms containing $p^0$ cancel, and the Koszul formula for the left-invariant frame gives $\diff p_i/\diff\lambda = \tensor{C}{_{ji}^\ell}\, p^j p_\ell$. With $\diff t/\diff\lambda = p^0 = \absolg{\bm p}$, the Vlasov equation \eqref{eq: Vlasov} becomes \eqref{eq_Vlasov_Bianchi}.

\para{Volume preservation} The right-hand side of \eqref{eq_characteristics} is divergence free in $p_i$: when $\p_{p_i}$ acts on $p^j$ or on $\absolg{\bm p}^{-1}$, the result vanishes by the antisymmetry of $\tensor{C}{_{ji}^\ell}$ in $j,i$, and when it acts on $p_\ell$, by $\tensor{C}{_{ji}^i} = 0$ (class A). Hence, the flow $\bar{\bm p} \mapsto \bm P(t, \bar{\bm p})$ of the characteristics with $\bm P(t_0, \bar{\bm p}) = \bar{\bm p}$ preserves the volume form $\bdiff p_1 \wedge \bdiff p_2 \wedge \bdiff p_3$, i.e., its pull-back under the flow is $\bdiff \bar p_1 \wedge \bdiff \bar p_2 \wedge \bdiff \bar p_3$.

\section{Linear algebra for Section~\ref{sec_main_result_proof}}\label{App: linear algebra}

The following lemma gives the matrix $\mathcal{K}_{\wm}$ in~\eqref{eq: Lyapunov J}.
\begin{lemma}\label[lemma]{lem: Lyapunov}
Let $\alpha > 0$, and let $A_{\wm}$, $\wm \in [-1,1]$, be real $2m \times 2m$ matrices depending smoothly on $\wm$, with eigenvalues $-\alpha \pm \mathrm{i}\lambda_k(\wm)$, $k = 1, \dots, m$, where $0 < \lambda_1 < \dots < \lambda_m$. Then, there is a symmetric matrix $\mathcal{K}_{\wm}$, smooth in $\wm$ and positive definite uniformly in $\wm \in [-1,1]$, such that
\begin{equation*}
    A_{\wm}^T \mathcal{K}_{\wm}
    +
    \mathcal{K}_{\wm} A_{\wm}
    =
    -2\alpha\, \mathcal{K}_{\wm}
    \,.
\end{equation*}
\end{lemma}
\begin{proof}
Fix $\wm \in [-1,1]$, and let $\widetilde{A} \coloneqq A_{\wm} + \alpha \mathbb{I}$. Its eigenvalues are $\pm \mathrm{i}\lambda_k$, $k = 1, \dots, m$. For each $k$, let $\bm\zeta_k + \mathrm{i} \bm\theta_k$, with $\bm\zeta_k, \bm\theta_k \in \R^{2m}$, be an eigenvector of $\widetilde{A}$ for $\mathrm{i}\lambda_k$. Since $\widetilde{A}$ is real, taking real and imaginary parts gives $\widetilde{A} \bm\zeta_k = -\lambda_k \bm\theta_k$ and $\widetilde{A} \bm\theta_k = \lambda_k \bm\zeta_k$. Let $B \coloneqq (\bm\zeta_1, \bm\theta_1, \dots, \bm\zeta_m, \bm\theta_m)$ be the matrix with these columns. It is invertible, because the eigenvalues are distinct, and $B^{-1} \widetilde{A} B$ is block diagonal with the blocks
\begin{equation*}
    \begin{pmatrix} 
        0 & \lambda_k \\ 
        -\lambda_k & 0 
    \end{pmatrix}
    \,, \qquad
    k
    =
    1, \dots, m
    \,,
\end{equation*}
hence antisymmetric. This is the real Jordan form of $\widetilde{A}$ (cf., e.g., \cite[Theorem~3.4.1.5]{HornJohnson2013}). Therefore, $\mathcal{K}_{\wm} \coloneqq (B^{-1})^T B^{-1}$ satisfies
\begin{equation*}
    \widetilde{A}^T \mathcal{K}_{\wm}
    +
    \mathcal{K}_{\wm} \widetilde{A}
    =
    (B^{-1})^T \left[ \big(B^{-1} \widetilde{A} B\big)^T + B^{-1} \widetilde{A} B \right] B^{-1}
    =
    0
    \,,
\end{equation*}
which is the claim. Moreover, $\bm x^T \mathcal{K}_{\wm} \bm x = |B^{-1} \bm x|^2 > 0$ for $\bm x \neq \bm 0$. Since the eigenvalues remain distinct for all $\wm \in [-1,1]$, the eigenvectors, and hence $\mathcal{K}_{\wm}$, can be chosen to depend smoothly on $\wm$. The smallest eigenvalue of $\mathcal{K}_{\wm}$ is then a positive continuous function on $[-1,1]$, and therefore bounded below by a positive constant.
\end{proof}

\end{appendices}

\printbibliography

\end{document}